\documentclass[11pt,a4paper]{article}

\usepackage[T1]{fontenc}
\usepackage[utf8]{inputenc}
\usepackage[english]{babel}
\usepackage{lmodern}
\usepackage{microtype}
\usepackage[margin=1in]{geometry}
\usepackage{graphicx}
\usepackage{subcaption}
\usepackage{booktabs}
\usepackage{tabularx}
\usepackage{array}
\usepackage{xcolor}
\usepackage{enumitem}
\usepackage[numbers,sort&compress]{natbib}
\usepackage[hidelinks]{hyperref}
\usepackage{orcidlink}
\usepackage{placeins}


\graphicspath{{figures/}}

\newcolumntype{Y}{>{\raggedright\arraybackslash}X}

\title{From orienteering maps to 3D-printed tactile maps:\\
       an open-source tool co-designed with blind readers}
\author{Gregorio Pisaneschi\,\orcidlink{0000-0001-6221-4811}\\[2pt]
        \small Department of Electrical, Electronic and Information Engineering
        ``Guglielmo Marconi''\\
        \small University of Bologna, 40136 Bologna, Italy\\
        \small\href{mailto:gregorio.pisaneschi@unibo.it}{\texttt{gregorio.pisaneschi@unibo.it}}}
\date{December 2026}

\begin{document}
\maketitle

\begin{abstract}
Orienteering maps are drawn for the eye, with colour for the kinds of ground
and small symbols for trees, walls and steps. This paper presents
pdf-map-to-stl, an open-source program that turns the vector PDF of an existing
orienteering map into a tactile plate for 3D printing, without redrawing the
map. The program recognises each map symbol from its colour and line width and
builds a model with three levels of height, seven textures, Braille and raised
print letters, a compass rose, a scale, a you-are-here cone and a QR code. It
also writes a tactile legend and a description for screen-reader users. On one
plate from each of three sample maps, the ground of the model agreed with the colours
of the map on at least 99.8\,\% of the pixels compared. The program also reads the maps
that the website OpenOrienteeringMap draws from OpenStreetMap for any area. In the
square that we compared, such a map lacked the arcades that a local club's map shows
and marked paved ground as forbidden. The design draws on published
guidelines for tactile graphics and on comments from blind readers, and the
paper lists where the defaults depart from the guidelines. The smallest size of
each feature follows from the nozzle width and the layer height of the printer,
which are settings. Blind readers commented on early city plates and then on
orienteering plates. Plates were later shown at a public event in Bologna with an audio
guide, whose rules for giving directions to a hand we report. After the event,
three blind readers tried the program itself, and its pages changed after their
comments. The feedback is qualitative. There was no measured usability study, the
features added after the event have not yet been touched by blind readers, and no
blind person is known to have made a plate alone with the program. The code is
released under the GNU AGPL, version 3 or later.
\end{abstract}

\section{Introduction}\label{sec:intro}
Orienteering is a sport of navigation with a map, and its maps describe a
place in detail at walking scale. The International Orienteering Federation
specifies them for forest \citep{isom2017} and for urban sprint races
\citep{issprom2019}. Colour tells walkable from impassable ground, and small
symbols mark trees, hedges, low walls, steps and fountains. In a city the map
already classifies streets, arcades, courtyards and flower beds.

A blind reader needs the same place in another form. Fingers tell apart only a
few heights and a few textures; guidelines for tactile graphics recommend at
most five textures on one graphic \citep{bana2010,invisible2024}. A
tactile map therefore keeps a few broad categories and drops most of the
detail. A draft guidebook from the Norwegian Orienteering Federation describes
how to make such a map from an orienteering map. An operator converts the map,
in the mapping software, into a simplified black symbol set at 1:500 or 1:1000,
printed on A4 sheets for tactile thermoform machines \citep{nof2025guidebook}.
Each new area needs this work by hand. Labels need raised print letters as well
as Braille, because about 80\,\% of blind people do not read Braille, according
to the Italian guidelines \citep{lve2023}.

Consumer 3D printers can build several heights and textures into one object,
and several systems make tactile maps automatically from geographic data such as
OpenStreetMap \citep{watanabe2014,gotzelmann2014,touchmapper}. This project
started from plates of Bologna made with one of them, Touch Mapper. Whole
buildings were missing from those plates, such as Palazzo Re Enzo in Piazza
Maggiore, which OpenStreetMap does contain. The orienteering maps of the same
areas, drawn by local clubs, were more complete, with arcades, steps and flower
beds, and were available as vector files.

\begin{figure}[!tbp]
  \centering
  \begin{subfigure}[b]{0.52\textwidth}
    \includegraphics[width=\linewidth,alt={Orienteering map of a few city blocks: dark grey buildings with light
      grey arcades along them, pale paved ground, orange open land and green
      dots for trees.}]{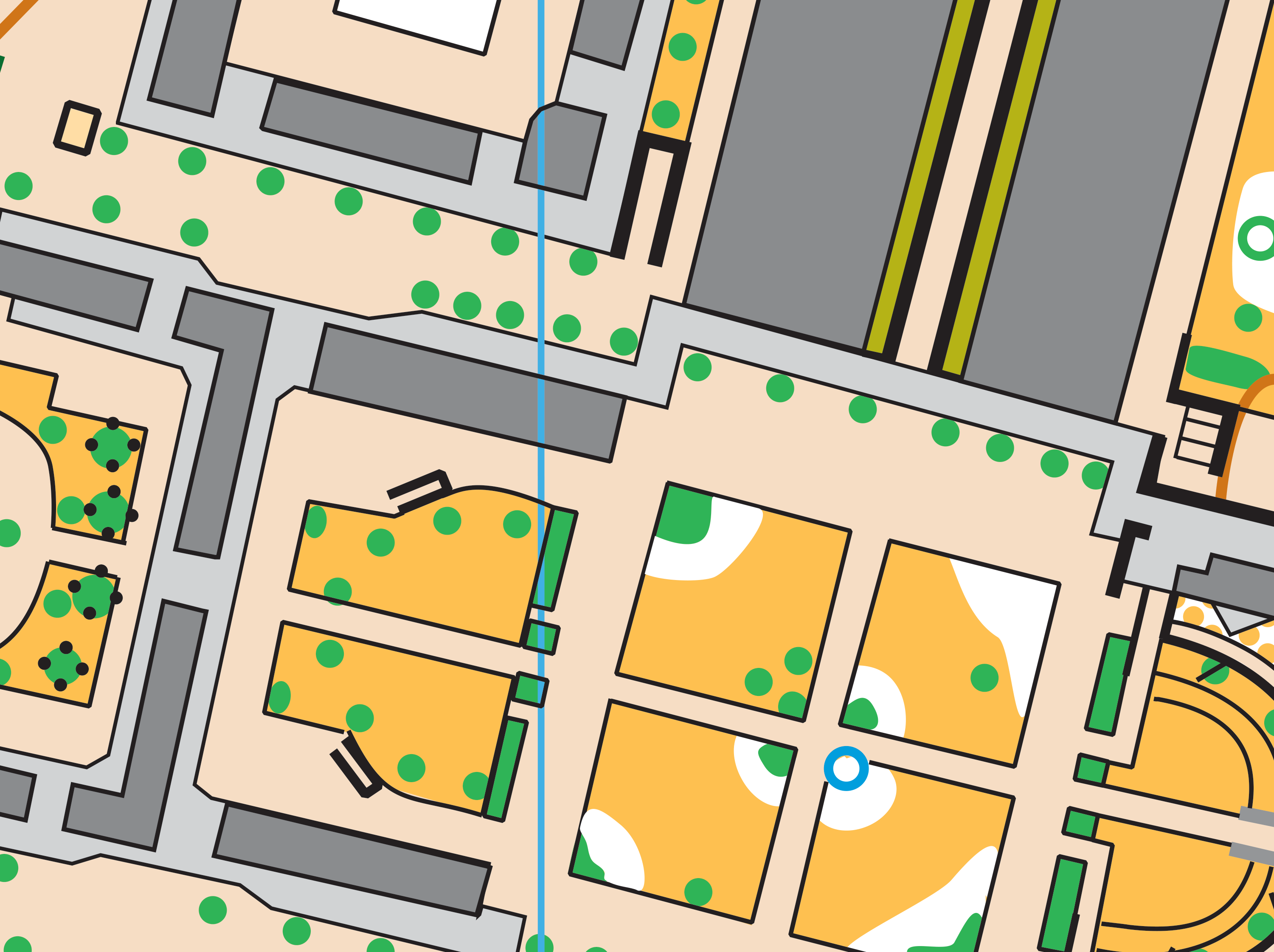}
    \caption{Orienteering map, 1:5000}
  \end{subfigure}\hfill
  \begin{subfigure}[b]{0.39\textwidth}
    \includegraphics[width=\linewidth,alt={The plate seen from above. A band at the top holds the title NAVILE
      and the scale 1:1000 in Braille and letters, a scale bar, a QR code
      and a compass rose. Below are the blocks of the map, each kind of
      ground with its own texture, and a black dot for the cone.}]{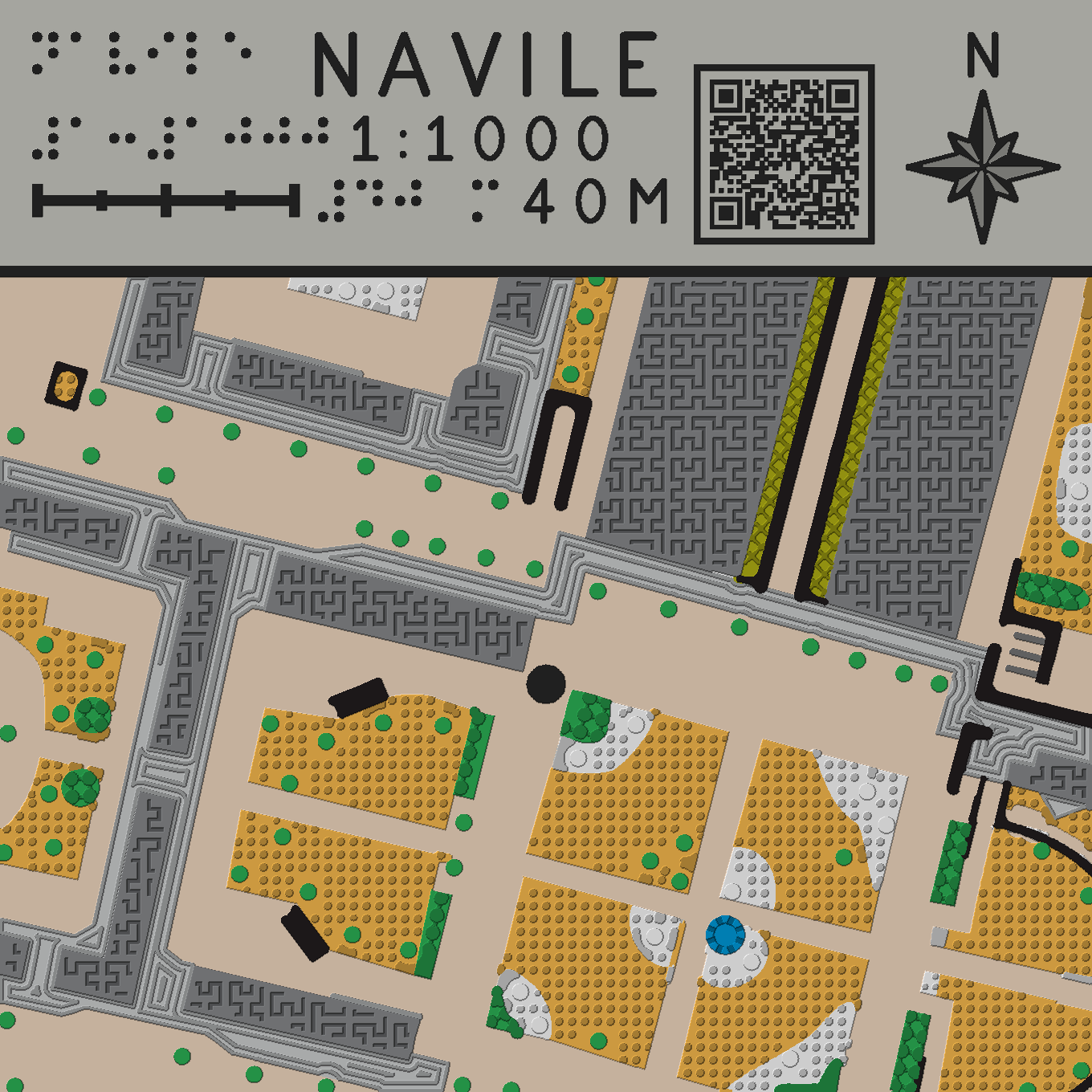}
    \caption{Plate, version 0.10.0}
  \end{subfigure}
  \caption{The Navile area in Bologna. (a) A window of the orienteering map
  (NightB-O \citep{nightbo}). (b) The plate that version 0.10.0 builds from it,
  170\,mm wide at 1:1000, as a rendering of the 3D model. The strip at the top
  holds the title, the scale and the length of the scale bar in Braille and
  raised print, a QR code and a compass rose; the black dot is the you-are-here
  cone. Figure~\ref{fig:prints} shows printed plates.}
  \label{fig:navile}
\end{figure}

This paper presents pdf-map-to-stl \citep{pdfmaptostl}, a program that turns
the vector PDF of an orienteering map into a tactile plate for 3D printing
(Figure~\ref{fig:navile}). Its contributions are:
\begin{enumerate}[nosep]
  \item an automatic pipeline from the vector PDF of a club's map, or of a map
        drawn from OpenStreetMap, to a printable plate, with a tactile legend and a
        description for screen readers (Section~\ref{sec:tool});
  \item tactile design choices tied to published sources and to the nozzle width
        and layer height of the printer, with the points where they depart from
        the sources (Section~\ref{sec:design});
  \item a record of what blind readers said about the plates and about the
        program, and of what changed, and rules for an audio guide that leads a
        hand across a plate
        (Section~\ref{sec:iterations});
  \item open code in which every design choice is a documented setting.
\end{enumerate}

\section{Related work}\label{sec:related}
\subsection{Guidelines and studies of touch}
Wabi\'nski et al.\ reviewed research and practice on tactile maps; among their
recommendations are at least 0.5\,mm between two height levels and at most five
levels, and they point out where the sources disagree
\citep{wabinski2022review}. The Braille Authority of North America asks for at
least 3\,mm between elements, at most five textures, symbols of about 6\,mm and
areas of at least $6\times6$\,mm, and makes the you-are-here symbol the most
prominent one \citep{bana2010}. The Italian LVE guidelines ask for as little
information as possible, no frame, a dome for the you-are-here point, a scale,
and raised print letters next to Braille \citep{lve2023}. The In-VisIBLe
guidelines, written for 3D architectural models, add a title and a legend and
place Braille on standing or inclined surfaces \citep{invisible2024}. Shorter
documents cover outdoor maps, with a north arrow labelled in Braille
\citep{nps2008}, and raised characters on signs \citep{ada2010}.

Some of these rules have been tested. Thirty participants with visual
impairments read 3D-printed maps on which areas, lines and point symbols had
either the same height or different heights (0.56, 1.12 and 1.68\,mm). On two of
the three kinds of task, different heights cut the number of unsolved tasks from
83 to 3 \citep{wabinski2022height}. Matsumori et al.\ found that blind readers
tell two dot patterns apart more reliably when their dot spacing differs by more
than 4\,mm \citep{matsumori2014}. A practical guide to Braille printed in layers
reports that the standard 0.5\,mm dot, built from three layers, has hard edges
that catch the finger, while dots 0.2\,mm high, a single layer, were comfortable
in tests with Braille readers \citep{allan_braille}. Brittell et al.\ compared
the same symbols on microcapsule paper, embossed paper and 3D-printed plastic
with 18 participants. The printed symbols were told apart faster; some
participants disliked their sharp corners and others preferred their crisp edges
\citep{brittell2018}.

\subsection{3D-printed tactile maps}
In a controlled study with 16 touch readers, Holloway et al.\ found that 3D
models were preferred to tactile graphics, allowed icons that were easier to
understand, gave better short-term recall and made the relative height of map
elements easier to grasp; audio labels took the place of Braille
\citep{holloway2018}. In a comparison of 12 production techniques with 21
participants, paper-based maps offered high tactile comfort but lower accuracy,
legibility and durability, and PolyJet and UV printing scored highest overall
\citep{wabinski2026techniques}. Early-blind participants formed better cognitive
maps from 3D mazes than from 2D tactile ones, while late-blind participants did
equally well with both \citep{bleau2023}. Of more than 200 printed icons for
street and park maps, 33 were recognised at once and 34 more were easy to learn
\citep{holloway2023tacticons}. Holloway et al.\ also tested 3D-printed maps with
blind and low-vision visitors at a public event \citep{holloway2019}, the
setting closest to the event described in Section~\ref{sec:iterations}, and
Crawford et al.\ co-designed a 3D-printed campus map with blind and low-vision
students \citep{crawford2024}.

\subsection{Automatic production}
A systematic review screened more than 500 studies on automatic map generation
and found no comprehensive solution for tactile maps \citep{wabinski2019slr}.
The systems that exist start from geographic data. Watanabe et al.\ create
tactile maps from OpenStreetMap \citep{watanabe2014}. G\"otzelmann and Pavkovic
turn the rules of published guidelines into a formal rule set, filter
OpenStreetMap data with it and build models with several height levels for
consumer 3D printers \citep{gotzelmann2014}. \v{S}tampach and
Mul\'i\v{c}kov\'a wrote scripts for a GIS that produce a grid of map sheets of
the city of Brno at 1:2500 \citep{stampach2016}. Jiang et al.\ built a
semi-automated pipeline from OpenStreetMap whose maps of street intersections
can be customised in size, features, geometry processing and symbols
\citep{jiang2023}. Touch Mapper builds 3D-printable maps of any address from
OpenStreetMap and marks the chosen place with a cone \citep{touchmapper}.

\subsection{Orienteering maps}
For orienteering, the only guidance we found is the draft guidebook of the
Norwegian Orienteering Federation, from the project ``Vis veg med Orientering''
\citep{nof2025guidebook}. It reduces orienteering maps to black symbols for
paved ground, meadow, forest, out-of-bounds areas, buildings, water, barriers,
trees, objects, boulders and north. pdf-map-to-stl starts from the same
categories and builds a 3D object from the original map file, in which a mapper
has already surveyed and classified the ground. We are not aware of another tool
that does this, although our search of the literature was not systematic.

\section{The tool}\label{sec:tool}
This section describes version 0.10.0, of 28 December 2026. The first version of
this paper (\href{https://arxiv.org/abs/2612.32577v1}{arXiv:2612.32577v1}) described
version 0.8.6. Both versions of the program are archived (see Declarations).

\subsection{Making a plate}\label{sec:making}
The program runs on the operator's computer and shows its interface as a page
in the web browser, in Italian or English (Appendix~\ref{app:interface}). The
operator opens the PDF of the map, chooses a simple or a detailed plate, and
gives two places as latitude and longitude: the centre of the map, often already
in the file name, and the point where the reader will stand. The plate is
centred on that point and marks it with a cone. The operator then starts the
build and saves the files for the slicer. A PDF that holds only a picture is
refused, because the program needs the vector drawing.

The default plate is 170 by 170\,mm at 1:1000, so 1\,cm on the plate is 10\,m on
the ground. It fits the 180\,mm bed of the reference printer, a Bambu Lab A1
mini with a 0.4\,mm nozzle, 0.12\,mm layers and PLA. At this scale, and before any
simplification, 72 to 90\,\% of the details of the three sample maps are wide
enough for a finger by the limits of the program, which are 3\,mm for a gap and
1\,mm for a raised part. At 1:2000 about half of them are, and at 1:4000 less than
a third. On the author's computer, nine plates of this size, three places on each
sample map, took 17 to 105 seconds to build, and the six plates of
Section~\ref{sec:oom} took 18 to 201 seconds. The whole Santa Viola map, 1680 by
1188\,m, took 18 minutes on a plate 170\,mm wide. The operator therefore chooses an
area of the map.

\subsection{From vector paths to a plate}
\begin{figure}[!tb]
  \centering
  \begin{minipage}[b]{0.54\textwidth}
    \begin{subfigure}[b]{0.485\linewidth}
      \includegraphics[width=\linewidth,alt={The map window redrawn as flat coloured areas, one colour for each
        class.}]{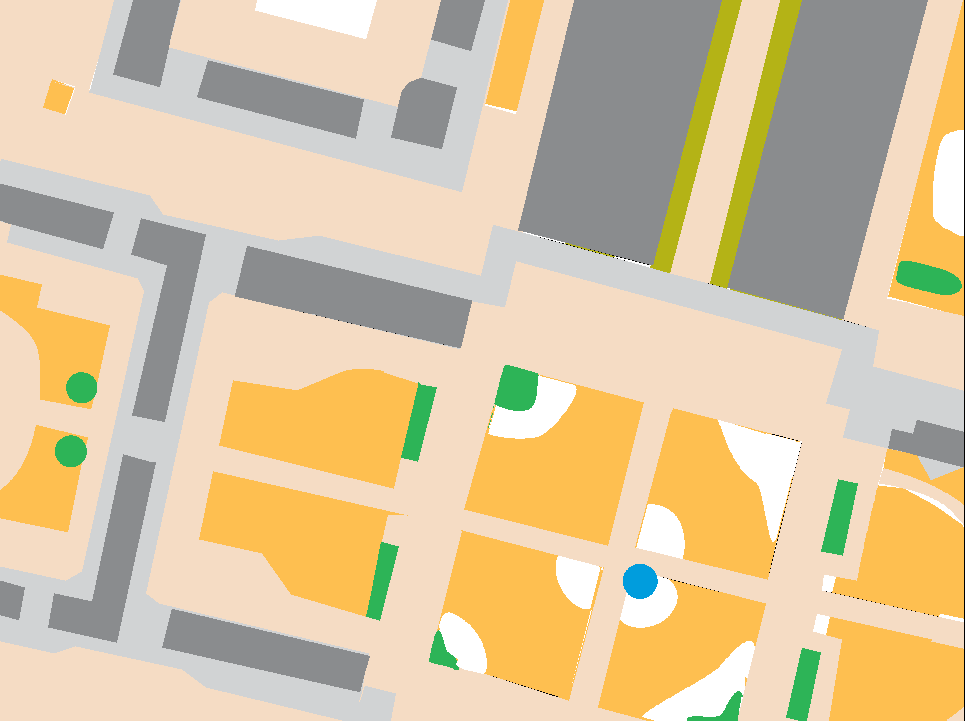}
      \caption{Classes found}
    \end{subfigure}\hfill
    \begin{subfigure}[b]{0.485\linewidth}
      \includegraphics[width=\linewidth,alt={The map window in pale colours, with thin red marks along a few
        edges and one red dot on the fountain.}]{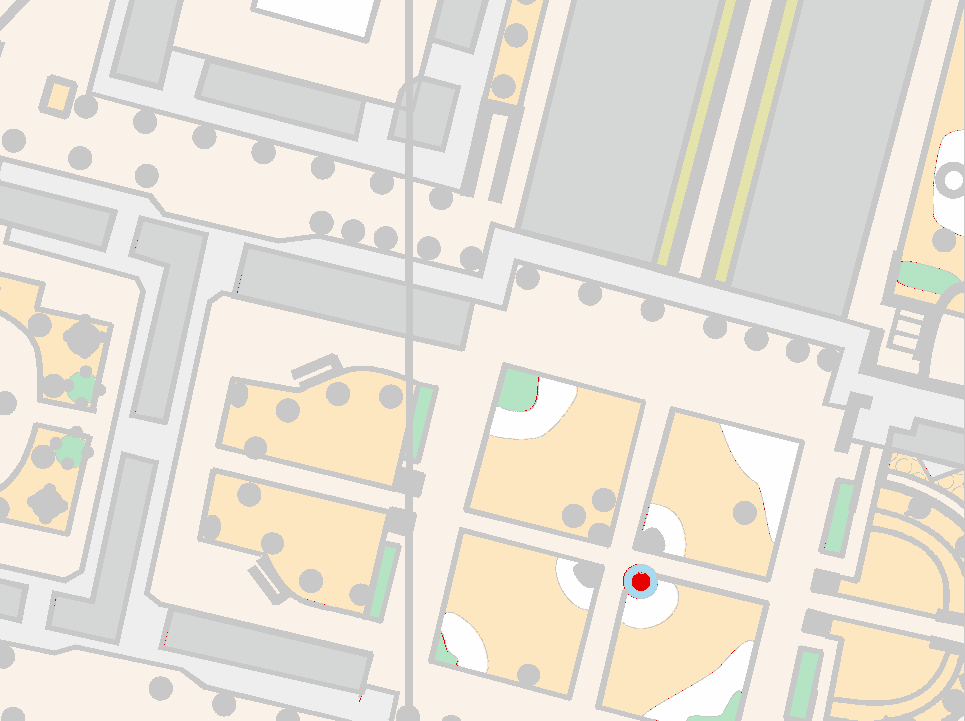}
      \caption{Comparison}
    \end{subfigure}
    \par\medskip
    \begin{subfigure}[b]{\linewidth}
      \includegraphics[width=\linewidth,alt={Part of the plate in 3D: grey buildings with a maze groove, ridged
        arcades beside them, green trees with flat tops, and a black wall at
        the edge of a dotted field.}]{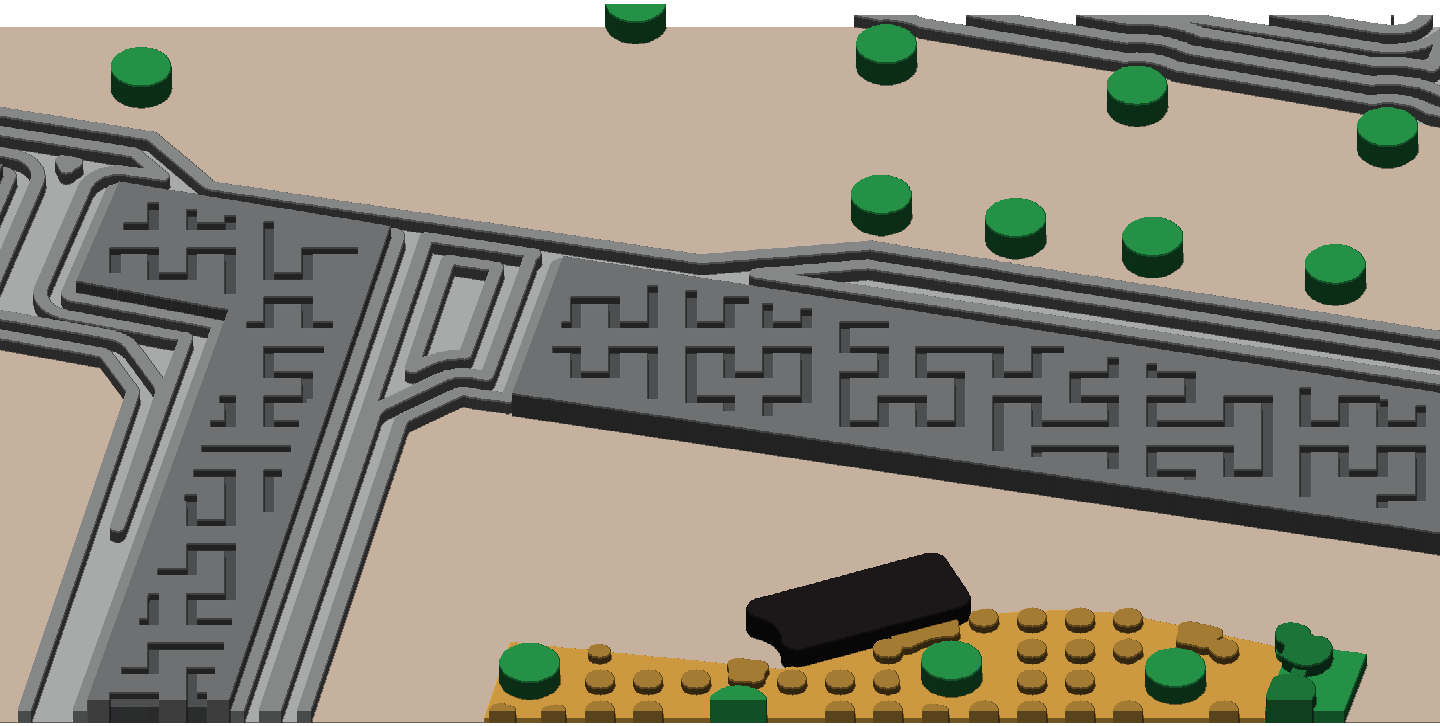}
      \caption{The 3D model, seen at an angle}
    \end{subfigure}
  \end{minipage}\hfill
  \begin{minipage}[b]{0.434\textwidth}
    \begin{subfigure}[b]{\linewidth}
      \includegraphics[width=\linewidth,alt={The plate in grey with coloured marks: a long orange strip for a
        narrow gap beside a large building, and small orange and blue spots
        for narrow gaps and small isolated areas. A key below lists five
        kinds of problem.}]{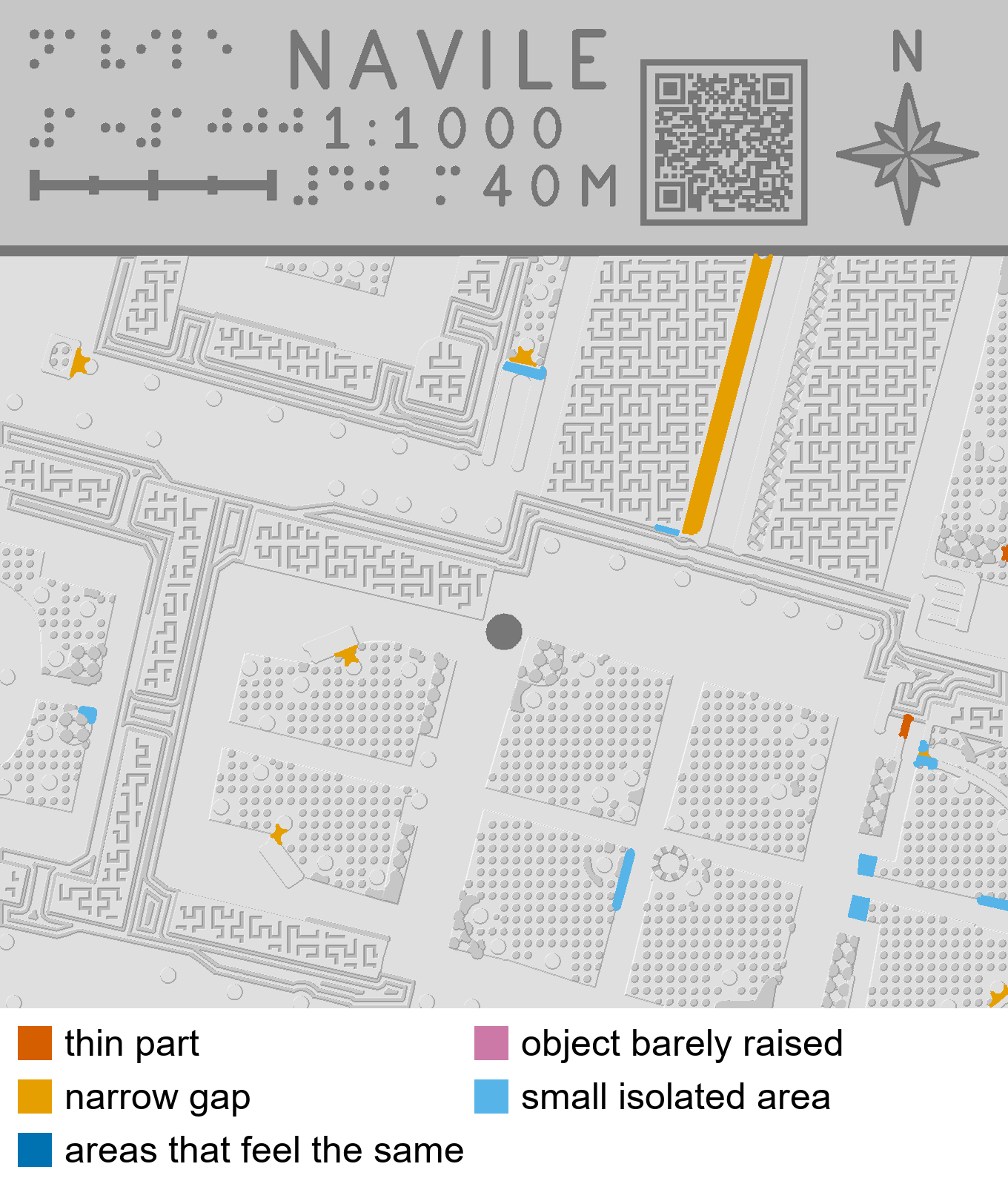}
      \caption{Tactile check}
    \end{subfigure}
  \end{minipage}
  \caption{From the PDF to the plate, for the window of
  Figure~\ref{fig:navile}. (a) The class found at each place, in the colours of
  the map. (b) The comparison with the PDF: the map is drawn pale, and red marks
  where the class found and the colour of the map disagree. (c) A part of
  the plate 60 by 45\,mm, seen from the south at 40 degrees with heights to
  scale, drawn from the height map of the model: buildings with their maze
  groove, arcades with ridges along the edge, trees as domes cut flat, open land
  as a field of dots and a wall as a black ridge. (d) The places that may be hard
  to feel.}
  \label{fig:process}
\end{figure}

An orienteering map exported to PDF is a set of vector paths, each with an exact
colour, line width and dash pattern. The program recognises each symbol from its
colour and line width, with 101 rules, and stairways and fountains also from their
shape. The symbols of ISOM and ISSprOM fall into 27 classes, listed in
Appendix~\ref{app:classes}. The program also reads what made the PDF (OCAD, OpenOrienteering
Mapper or the website of Section~\ref{sec:oom}) and uses the colours of that source. In the PDF, later shapes cover earlier
ones; the program replays this paint order with polygons to find which class is
visible at each place (Figure~\ref{fig:process}a). Each class becomes a solid
block of its own height on a base. The program then simplifies the details a
finger cannot tell apart, keeps open the ways between walls
(Section~\ref{sec:ways}), and adds the textures, the compass rose, the scale bar,
Braille and raised print letters, the cone and the QR code
(Figure~\ref{fig:process}c). Earlier versions also used an image of the map at
600\,dpi, and anti-aliasing, colour thresholds and misalignment between the image
and the paths caused errors. Since 23 November 2026 the program reads the vector
paths alone.

An image is now used only as a check. The program renders the PDF and
compares, pixel by pixel, the class that it found at each place with the colour of the
map there (Figure~\ref{fig:process}b). Two kinds of pixel are left out,
because they do not show the colour of one area: those covered by a symbol drawn on
top, such as a tree or a wall, and those whose colour matches no area, mostly on the
border between two areas, where the rendering blends the two colours. On one plate from each sample map the
two agreed on at least 99.92\,\% of the pixels compared
(Table~\ref{tab:tests}). The program makes this comparison before it simplifies the
details for touch. With a separate script we repeated it on the ground of the finished
plates, and the agreement was at least 99.8\,\%. Every symbol drawn in the three windows matched a rule;
on the two maps at 1:4000, two kinds of symbol matched the nearest colour of a
rule instead of an exact one, and the program reports this in its notes.

The classes and the map are compared through the same table of colours, so the check
finds errors of geometry and of paint order. It cannot find a colour assigned to
the wrong class. It cannot find a missing wall either, because the pixels under a wall
are left out, and it does not measure how the plate feels. The first version of this paper
did not say that the comparison comes before the simplification. It also
stated that every symbol in the three windows had been recognised, and this was
wrong. In the Casteldebole window, version 0.8.6 had taken four fences drawn in pure
black for the frame of the sheet and left them out, 268 of about 320\,m of walls and
fences, and the agreement was the same 99.99\,\%. Version 0.9.0 includes them.

\begin{table}[!htbp]
  \centering\small
  \caption{Checks on one plate from each sample map, built once with version
  0.9.0 on the author's computer, 170 by 170\,mm at 1:1000. Version 0.10.0 builds
  the same three models.}
  \label{tab:tests}
  \begin{tabular}{@{}lrr*{4}{>{\raggedleft\arraybackslash}b{1.8cm}}@{}}
    \toprule
    Map & Map scale & Build time & Window compared & Agreement as read & Agreement of the plate & Places flagged \\
    \midrule
    Navile       & 1:5000 & 75\,s & 80\,\% & 99.92\,\% & 99.83\,\% & 23 \\
    Santa Viola  & 1:4000 & 19\,s & 95\,\% & 100.00\,\% & 99.99\,\% & 12 \\
    Casteldebole & 1:4000 & 44\,s & 86\,\% & 99.99\,\% & 99.86\,\% & 29 \\
    \bottomrule
  \end{tabular}
  \par\smallskip
  \parbox{0.92\linewidth}{\footnotesize Window compared: share of the map window
  that could be compared with the PDF. Agreement: share of the pixels compared
  that have the colour of the map, for the classes as read and for the ground of the
  finished plate. Places flagged: thin parts, narrow gaps,
  narrow passages, objects barely raised and small isolated areas found by the tactile check.}
\end{table}

A last check looks for what may be hard to feel (Figure~\ref{fig:process}d):
parts too thin, gaps too narrow, neighbouring areas that feel the same, objects
barely raised and small isolated areas. Its limits come from the nozzle width
and the layer height (Section~\ref{sec:design}), and the places it finds are
listed in the print notes.

\subsection{Maps drawn from OpenStreetMap}\label{sec:oom}
Where no orienteering map exists, the website OpenOrienteeringMap draws one of any
area from OpenStreetMap data and exports it as a vector PDF \citep{oomap}. Version
0.10.0 also reads these files. The website has colours of its own and draws some
symbols as dashes or as a repeated motif, so the program has 34 rules for it, written
from the public style files of the website. We made six maps on the website, at 1:4000 to
1:10000: the centre of Bologna in two styles, a park and a suburb of the city, the
countryside south of it and a park in London. The website leaves out driveways unless one
asks for them, and we did not; the program reads this on the sheet and warns that they are
missing. We built one plate from each map, 170\,mm wide at 1:1000. The classes found agreed with
the PDFs on 99.1 to 99.7\,\% of the pixels compared, and the ground of the finished plates
on 94.7 to 99.6\,\%. Most of the difference is along the paths, which the website draws as
thin dashed lines and the program widens to 3\,mm. Every symbol in the six windows matched
a rule, but the small crosses for benches and litter bins matched the rule for the frame of
the sheet and were left out.

\begin{figure}[!tb]
  \centering
  \begin{subfigure}[b]{0.325\textwidth}
    \includegraphics[width=\linewidth,alt={Map of a square: grey buildings, light brown paved
      ground, black dashed lines for paths, olive green strips along two streets, small
      crosses and brown contour lines.}]{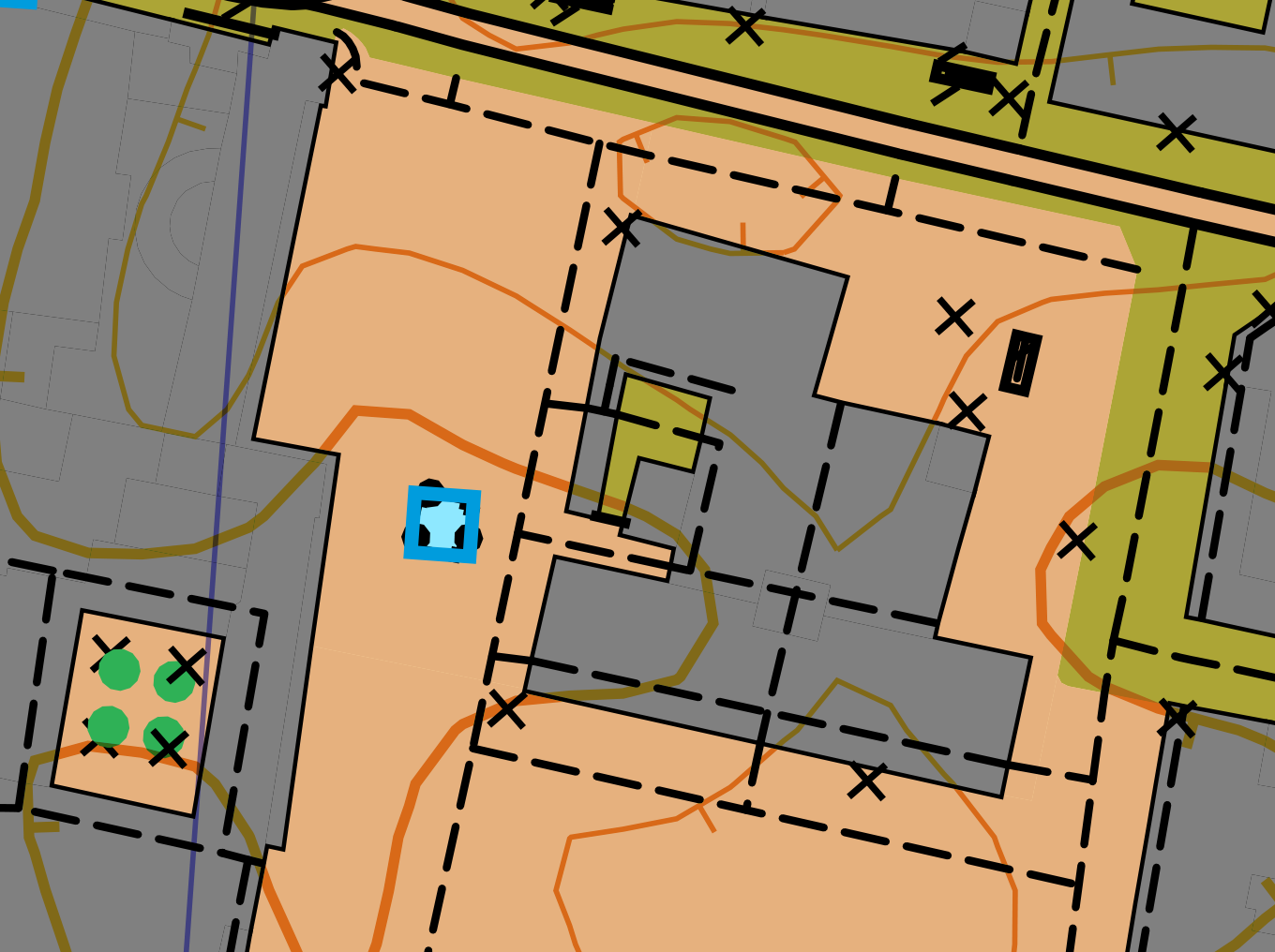}
    \caption{Map from OpenStreetMap}
  \end{subfigure}\hfill
  \begin{subfigure}[b]{0.325\textwidth}
    \includegraphics[width=\linewidth,alt={The plate built from that map. Smooth streets cut
      through the buildings, which have a maze groove. Strips of crossed ridges run along the
      street at the top and along the one on the right.}]{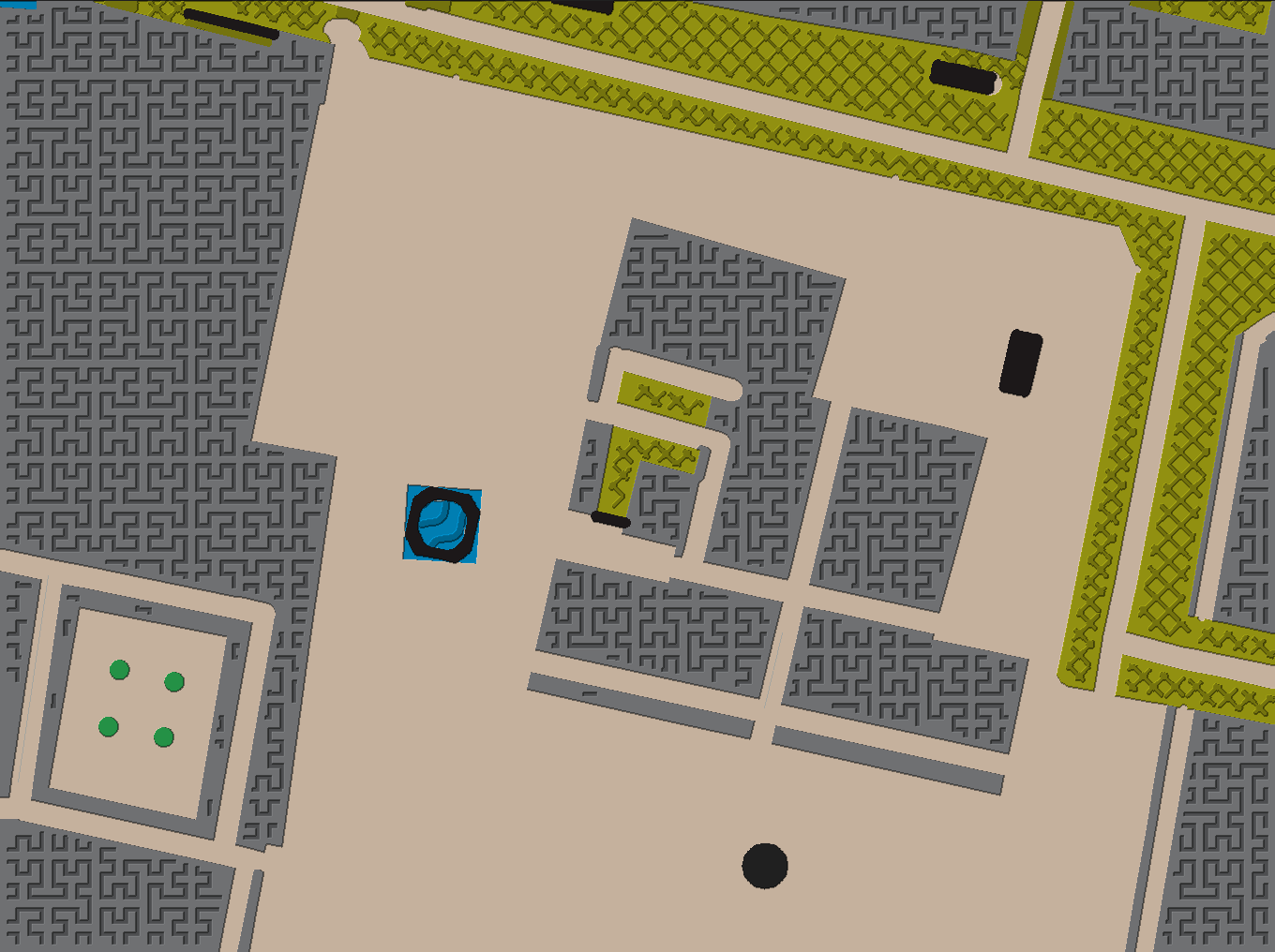}
    \caption{Plate from this map}
  \end{subfigure}\hfill
  \begin{subfigure}[b]{0.325\textwidth}
    \includegraphics[width=\linewidth,alt={The plate of the same square from the club's map. The
      ground is smooth from wall to wall, arcades with parallel ridges run along and through
      the buildings, and thin raised lines mark stairways.}]{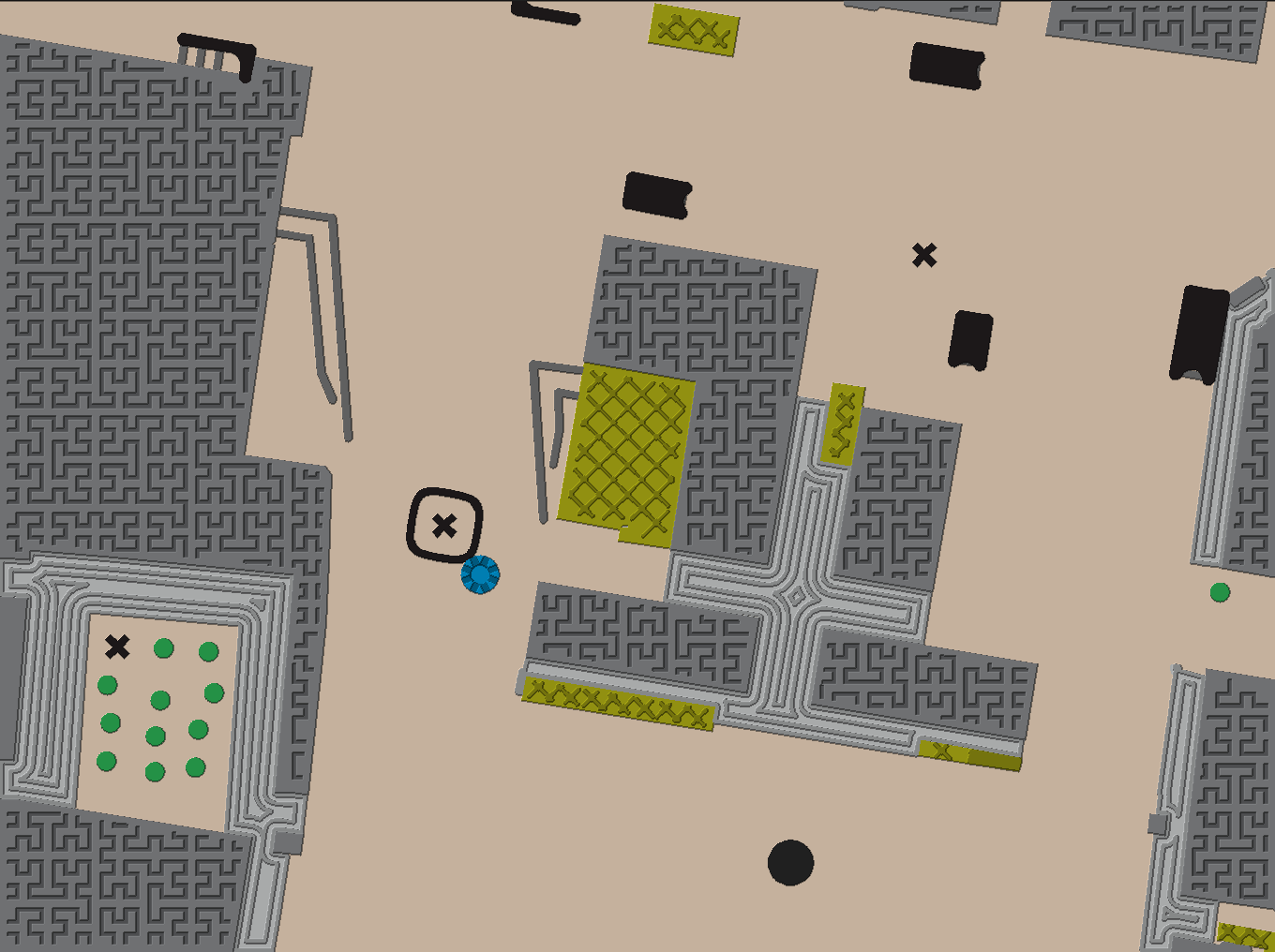}
    \caption{Plate from a club's map}
  \end{subfigure}
  \caption{Piazza del Nettuno and part of Piazza Maggiore, Bologna, from two maps. Each
  panel shows an area of 170 by 127\,m. (a) The map drawn by OpenOrienteeringMap
  \citep{oomap}. (b) The plate that version 0.10.0 builds from it at 1:1000. (c) The plate
  built from the map of Polisportiva Circolo Dozza, Orienteering, which has magnetic north
  at the top and is turned by about 3 degrees from the other. Crossed ridges mark forbidden
  areas, parallel ridges mark arcades, and the black dot is the cone. (b) and (c) are
  renderings of the 3D models. Data of (a) and (b): \copyright{} OpenStreetMap contributors,
  Open Database Licence. Contour lines of (a): Copernicus WorldDEM-30, \copyright{} DLR e.V.
  2010--2014 and \copyright{} Airbus Defence and Space GmbH 2014--2018, all rights reserved.}
  \label{fig:osm}
\end{figure}

OpenStreetMap is not surveyed for orienteering, so a plate from such a map can lack
features, or show an obstacle where one can walk. Figure~\ref{fig:osm} shows the same
square in Bologna from the website's map and from the map of a local club. Both plates
have the main buildings, among them Palazzo Re Enzo, which was missing from the Touch
Mapper plates. The club's map also has arcades and stairways. On the other plate the
arcades are part of the buildings, cut by a street where OpenStreetMap has a path under
them. The website draws residential, commercial and industrial areas in olive green, the
colour of areas that shall not be entered. On its plate two streets are lined by forbidden
strips, where the club's map shows paved ground. Forbidden areas cover 12\,\% of this
plate and 3\,\% of the other. We have compared only this place, on a map without driveways.

\subsection{What a build produces}
Each build saves the model as one STL file and as one file per layer, so that
the slicer can print layers in different colours (Figure~\ref{fig:event}b); the
tactile legend as a separate model; notes for whoever prints the plate; and a
description text for a screen reader. The description says how to hold the plate,
lists the legend, says what is where, with the map divided into thirds, and
states the scale and the place (Appendix~\ref{app:description}).

\subsection{Software}
The program is written in Python, in 12{,}289 lines and 30 modules, with 560
test functions. The quicker tests run automatically on Windows and Linux at every
change. Every choice that changes the plate is one of
671 settings, 221 of them basic, each with a default value and a help text in
Italian and English. The interface works with the mouse or with the keyboard
alone and announces the build phases and the errors to screen readers. The
accessibility checker axe found no violations in 11 states of the three pages, in
English and in Italian, among them a build in progress and a value that cannot be
used. Three blind readers tried version 0.8.6 (Section~\ref{sec:trial}). The author
chose the design, and the code was written with the AI coding assistant Claude
Code (see Declarations).

\section{Design for touch and for the printer}\label{sec:design}
The values in this section are defaults. We took each value from a published
source where we found one (Section~\ref{sec:related}) and changed it when blind
readers asked (Section~\ref{sec:iterations}). Table~\ref{tab:design} lists where
the defaults depart from the sources or from what readers asked.

\subsection{Heights}
The plate has three levels, 0.6\,mm apart, which is five layers of 0.12\,mm. Streets
are the base level and stay smooth, because the finger follows the route on them.
What one can walk on, such as open land and arcades, stands 0.6\,mm above them; what
one cannot pass, such as buildings, walls and other obstacles, stands 1.2\,mm above.
The steps are
close to the heights that Wabi\'nski et al.\ gave to areas, lines and point
symbols \citep{wabinski2022height}. On our plates the height says whether a place
can be crossed, and the texture says what kind of place it is. Water is an exception,
because it is a hollow 0.6\,mm deep. In ponds and lakes, waves rise from its floor to
0.24\,mm below the streets, so we count water with the street level. With a base of
1.8\,mm the plate is 3\,mm thick; only the you-are-here cone is higher.

\subsection{Sizes that the printer can make}
Two settings, the nozzle width and the layer height, set every minimum size.
With a 0.4\,mm nozzle and 0.12\,mm layers, raised dots and borders are at least
two nozzle widths wide (0.8\,mm); ridges are at least one extrusion line
(0.45\,mm), with a node where two ridges cross; grooves are at least one nozzle
width (0.4\,mm); and every height is a whole number of layers. A dome printed in
layers ends in a point, so every dome is cut flat where it is two nozzle widths
across. Edges are rounded over two layers.

Braille keeps its standard size at any map scale and follows the Italian Braille
code, without the capital sign, a choice for short labels. Its dots are cut flat
at about 0.48\,mm, four layers; readers of our plates preferred lower dots
because they felt less spiky. The program also writes the words of each Braille
label in raised capital letters without serifs. They are 10\,mm high on the plate,
beside or under the Braille, and 7\,mm high on the legend, above it.

\subsection{Ways between walls}\label{sec:ways}
\begin{figure}[!tbp]
  \centering
  \begin{subfigure}[b]{0.325\textwidth}
    \includegraphics[width=\linewidth,alt={Part of an orienteering map: a stream runs from the top left to the
      bottom right, a footbridge with a black line on each side crosses it in
      the middle, and thick black fences run along two olive green areas.}]{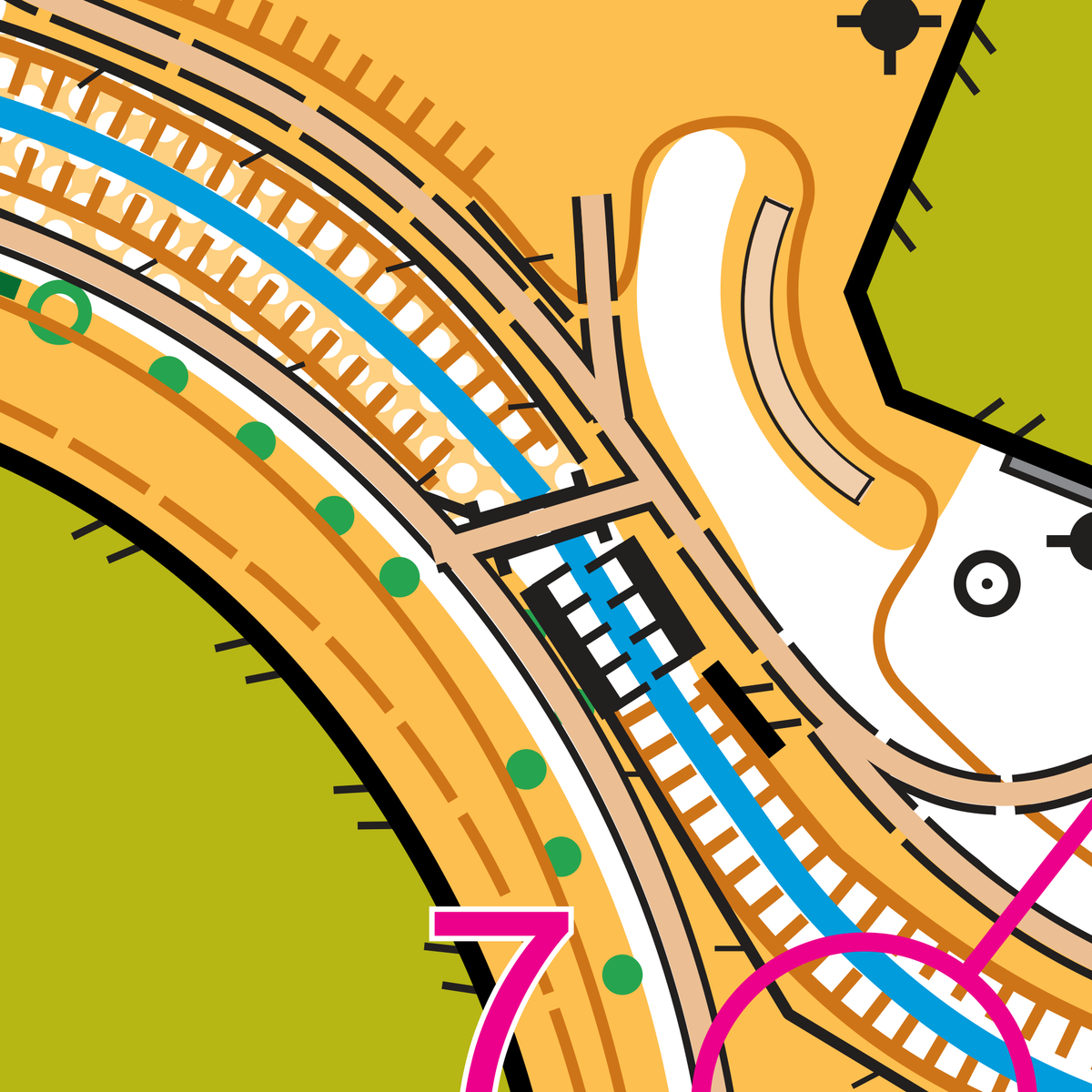}
    \caption{Orienteering map}
  \end{subfigure}\hfill
  \begin{subfigure}[b]{0.325\textwidth}
    \includegraphics[width=\linewidth,alt={The same place on the plate. Where the footbridge was there is a solid
      black block, and the two areas with crossed ridges have no fence.}]{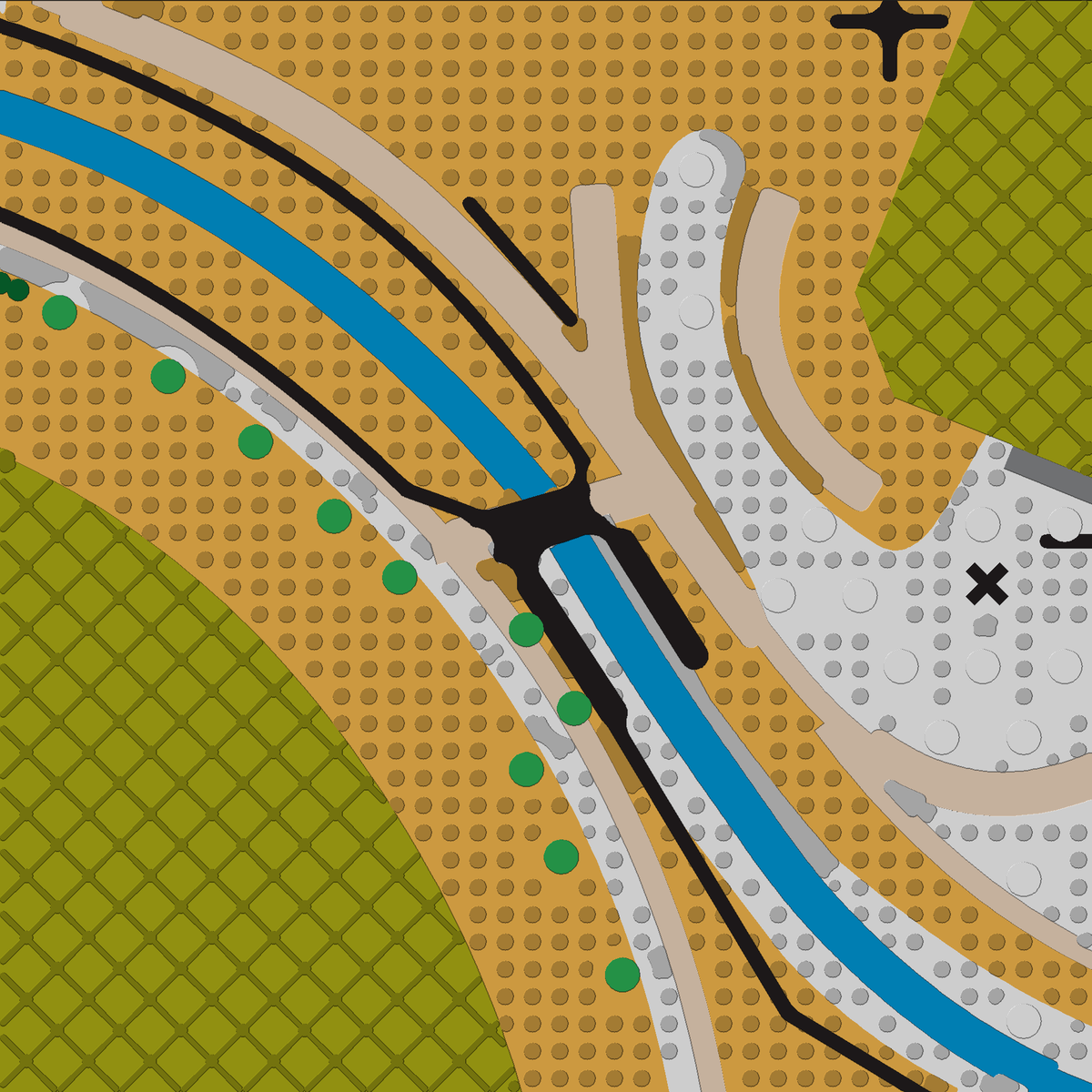}
    \caption{Version 0.8.6}
  \end{subfigure}\hfill
  \begin{subfigure}[b]{0.325\textwidth}
    \includegraphics[width=\linewidth,alt={The same place on the plate. The footbridge is a smooth way between two
      thin black walls, and black walls run along the two areas with crossed
      ridges.}]{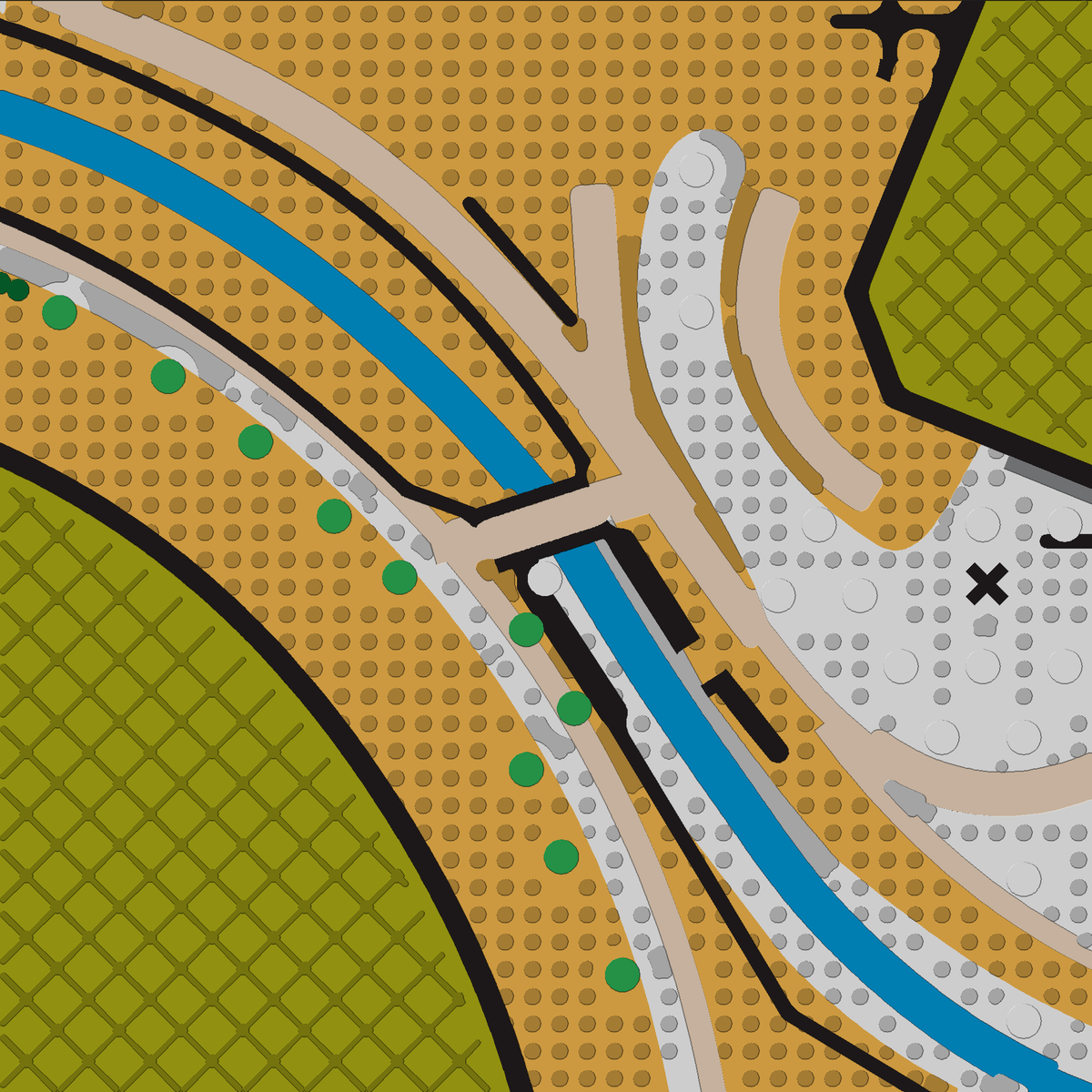}
    \caption{Version 0.9.0}
  \end{subfigure}
  \caption{A footbridge over a stream on the Casteldebole map. Each panel shows an
  area of 80 by 80\,m. (a) The orienteering map (NightB-O \citep{nightbo}); the magenta marks are a
  course, which the program leaves out. (b) The plate at 1:1000 with version 0.8.6:
  the walls of the bridge are joined and close it, and the fences in pure black
  along the two forbidden areas are missing. (c) The plate with version 0.9.0: the
  bridge is open, 3\,mm wide, and the fences are there. (b) and (c) are renderings of
  the 3D models.}
  \label{fig:ways}
\end{figure}

On the map a gate, a stairway, an alley or a footbridge is often a narrow gap
between two walls. On the plate a wall is at least 1\,mm wide, and two raised parts
need about 3\,mm between them, the least distance that the BANA guidelines allow
between symbols \citep{bana2010}. Up to version 0.8.6 the program joined two walls
closer than this, and the way between them became an obstacle on the route. Since
version 0.9.0 a way that is at least 0.25\,mm wide on the map stays open. The program
widens it to 3\,mm and moves the walls aside (Figure~\ref{fig:ways}). Where there is
no room for two ways side by side, the one along a street or a path comes first, and
the other is narrower, at least 2.1\,mm, or stays closed.

ISSprOM asks for at least 0.4\,mm between the symbols of features that cannot be
crossed \citep{issprom2019}. We chose a lower limit because the maps go below it. At
1:1000 the three sample maps and the two maps of the event have 182 ways between walls
that would be narrower than 3\,mm on the plate, and 41 of these are drawn narrower than
0.4\,mm. Version 0.9.0 opens 179 of the 182. At 1:2000 it opens 294 of the 327 ways on
the three sample maps. We found no study of how to show by touch an opening narrower
than a finger, and no reader has touched these ways yet.

\subsection{Surfaces}
\begin{figure}[!tbp]
  \centering
  \begin{minipage}[b]{0.771\textwidth}
    \begin{subfigure}[b]{\linewidth}
      \includegraphics[width=\linewidth,alt={Tactile legend titled KEY, in two columns. Each symbol has its name
        beside it, in capital letters and below that in Braille. Left: QR
        point, canopy, building, thicket, barrier, tree. Right: street, open
        land, forbidden, stairs, fountain.}]{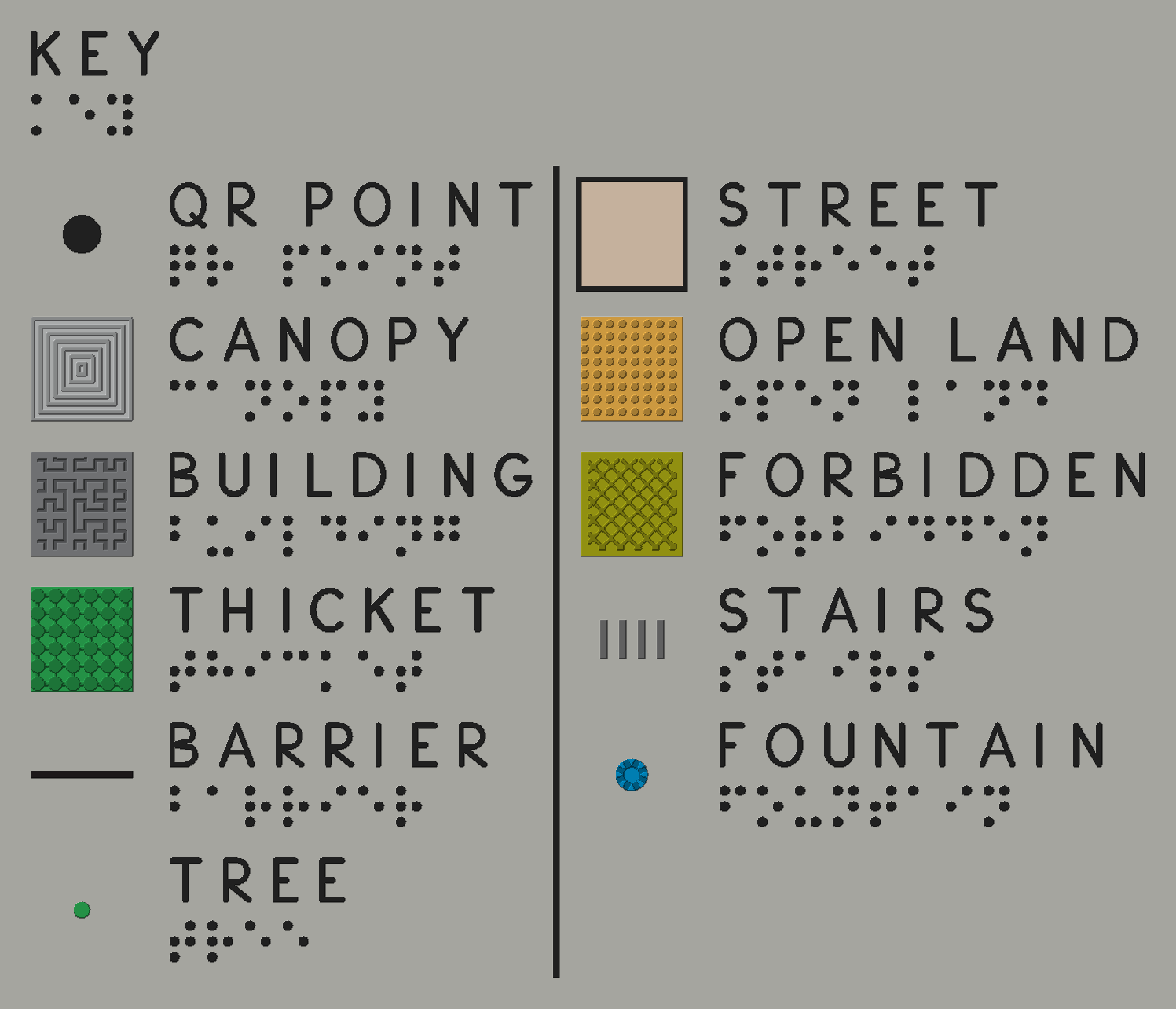}
      \caption{Tactile legend}
    \end{subfigure}
  \end{minipage}\hfill
  \begin{minipage}[b]{0.187\textwidth}
    \begin{subfigure}[b]{\linewidth}
      \includegraphics[width=\linewidth,alt={Close-up of an L-shaped building with a maze groove, with the
        parallel ridges of the arcades around it and smooth ground outside.}]{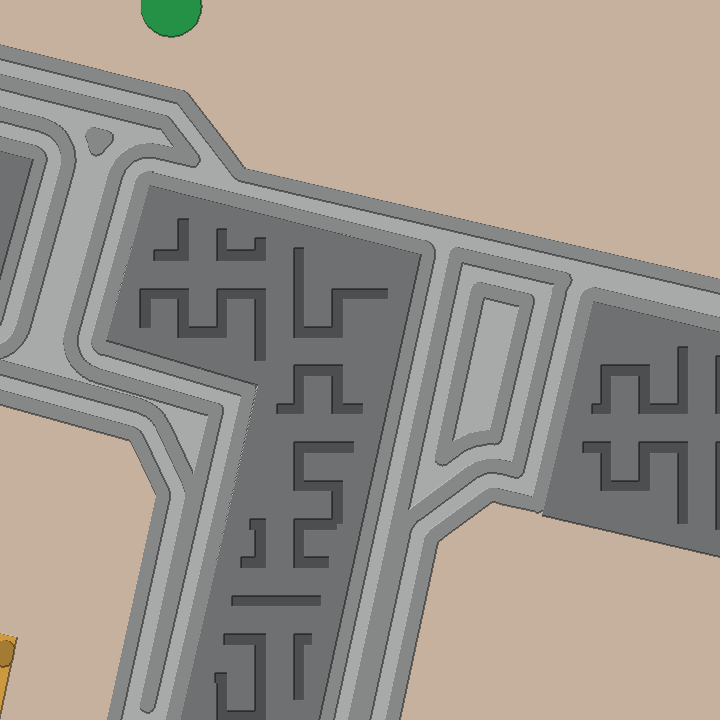}
      \caption{Building}
    \end{subfigure}
    \par\smallskip
    \begin{subfigure}[b]{\linewidth}
      \includegraphics[width=\linewidth,alt={Close-up of two dotted fields with single green domes for trees and
        two larger clusters of joined bumps for thickets.}]{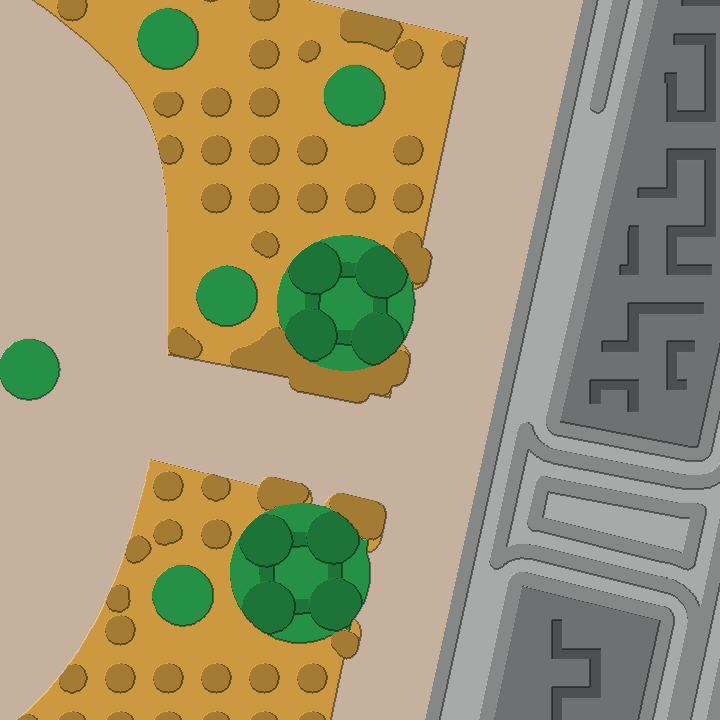}
      \caption{Open land}
    \end{subfigure}
    \par\smallskip
    \begin{subfigure}[b]{\linewidth}
      \includegraphics[width=\linewidth,alt={Close-up of an area with crossed diagonal ridges that stop just
        before its edge. On the right is a building with a maze groove, on
        the left a strip of dotted open land with two trees, at the top a
        smooth street.}]{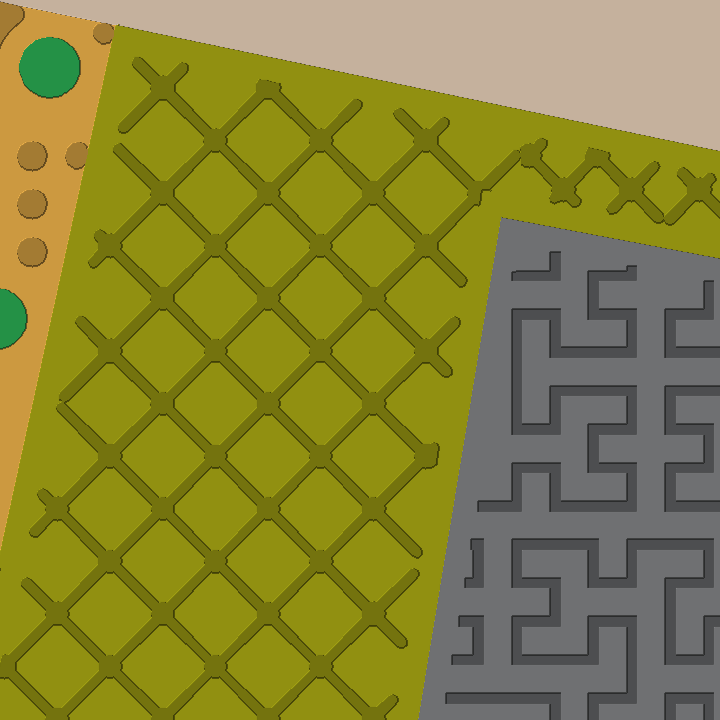}
      \caption{Forbidden}
    \end{subfigure}
  \end{minipage}
  \caption{(a) The tactile legend of the plate of Figure~\ref{fig:navile}b,
  English version. It lists only what is on the plate, each item in raised print
  with the Braille below; ``canopy'' is the ISSprOM term for arcades. (b)--(d)
  Close-ups about actual size, 30\,mm on each side, (b) and (c) of the same plate and
  (d) of another place on the Navile map. (b) A building with its maze groove and
  arcades with ridges that follow their edge. (c) Open land as a field of dots, trees
  as single domes, and thickets as clusters of soft bumps. (d) A forbidden area with
  crossed ridges, free for 1\,mm along the edge, beside a building.}
  \label{fig:details}
\end{figure}

Each surface should give a feel that the fingers recognise as a whole
(Figure~\ref{fig:details}). Open land is a field of small domes, 1.2\,mm wide at
the base and 0.8\,mm at the top, every 2\,mm. The dots are close on purpose, and
readers need not feel them one by one; they recognised open land in several
trials. Earlier plates gave open land and forest
dot spacings of 1 and 3\,mm, a difference below the 4\,mm that Matsumori et al.\
found blind readers need \citep{matsumori2014}, and readers confused the two.
Forest now has the same dots as open land, with a tree dome every 6\,mm.
Vineyards, which so far come only from the maps of Section~\ref{sec:oom}, have straight
rounded ridges 1.2\,mm wide every 3\,mm, as low as open land. ISSprOM draws the lines of a
vineyard in the direction of planting \citep{issprom2019}, but the website always draws
them upright, so the ridges do not show that direction. We found no source on vineyards in
tactile maps, and no reader has touched this surface yet.

Buildings carry a maze-like groove 0.4\,mm wide, chosen by the author so that
they feel slightly rougher than the smooth street. Arcades, the ISSprOM
``canopy'', have ridges 0.6\,mm wide every 1.2\,mm that follow the edge of the
area. Water has waves. Forbidden areas made by people have thin crossed ridges,
0.6\,mm high on a base of 0.6\,mm, and impassable vegetation has soft bumps joined by
thin saddles. Patterns of
things that grow have rounded edges and patterns of things that are built have
sharp ones, so the edge is a second cue. In forbidden
areas and in impassable vegetation the spacing depends on the size of the area. In
pieces up to 8\,mm wide the crossed ridges are 2\,mm apart and the bumps 2.8\,mm, so
that a narrow piece still holds enough of the pattern. In pieces 20\,mm wide or more
the distances are 3.2 and 3.6\,mm, because on wide areas the two surfaces were hard to
tell apart. We found no study of the right spacing for a large area, and no reader has
touched these values yet. Trees are single domes 2.5\,mm wide,
with 1\,mm free of texture around them, because point symbols get lost inside
textures \citep{wabinski2022height}.

In a forbidden area the ridges stop 1\,mm before the edge, and before a wall or a
hedge that stands on the area, so that a finger can feel where a building ends and
the area begins (Figure~\ref{fig:details}d). Readers had asked for this space. The
BANA guidelines recommend a blank space between two textures and give no width for
it \citep{bana2010}. We chose 1\,mm because, in a study with 15 blind Braille
readers, the narrowest grooves whose direction a finger could tell were 1.04\,mm wide
on average \citep{vanboven2000}. Where the area is narrow the ridges first come closer
together, then the space is halved and at last left out, so that all but the smallest
pieces keep their pattern.

\subsection{Position, north, scale and legend}
Each plate marks one point, where the reader stands, with a cone 6\,mm wide with
a rounded tip, 2.4\,mm higher than the buildings and with 3\,mm free of texture
around it; Touch Mapper also marks the chosen place with a cone
\citep{touchmapper}. A QR code opens the same point in Google Maps. North is an
eight-pointed compass rose with half of each point recessed and an N on the north
point. A scale bar 4\,cm long, in four parts, gives distances, and a line marks
where the map ends.

The legend is a separate plate (Figure~\ref{fig:details}a). It lists only the
classes found on the plate, because readers said that an entry missing from the
map confuses them, and the point where the reader stands comes first, as reported
by Schmitt and Casarin \citep{schmitt2026guidelines}. Each name is written in print
letters with the Braille below, the order that readers asked for and that the ADA
standards require on signs \citep{ada2010}. Forest has no entry of its
own. With readers, the author decided that a forest is many dense trees, and it
is read through the ``tree'' entry.

\subsection{Plates larger than the bed}
A plate larger than the bed is cut into equal tiles, joined by rounded dovetail
tabs, three per side, with a gap of 0.1\,mm per side. A small sample lets each
operator test the fit on their own printer.

\begin{table}[!tbp]
  \centering\small
  \caption{Where the default settings depart from the sources or from what
  readers asked. Values in millimetres.}
  \label{tab:design}
  \begin{tabularx}{\textwidth}{@{}l Y Y@{}}
    \toprule
    Feature & This tool & Sources and requests \\
    \midrule
    Heights & Streets 0, water $-0.6$, walkable areas $+0.6$, impassable
              features $+1.2$; walls as high as buildings
            & Areas 0.56, lines 1.12, point symbols 1.68
              \citep{wabinski2022height}; points and lines higher than areas
              (Edman, reported in \citep{schmitt2026guidelines}) \\
    Water & Recessed by 0.6
          & No recessed marks \citep{lve2023}; recessed lakes were among the
            clearest things in a field test \citep{holloway2019} \\
    Textures & Seven, including a recessed groove on buildings
             & At most five \citep{bana2010,invisible2024}; no recessed marks
               \citep{lve2023} \\
    Texture dots & 1.2 wide at the base, 0.8 at the top
                 & In dotted lines, wider than 2 or narrower than 0.7, so as not to
                   be taken for Braille (reported in
                   \citep{schmitt2026guidelines}) \\
    Small areas & Kept on the detailed plate; on the simple one, open land, forest
                  and arcades under $3\times3$ join what is around them
                & Areas of at least $6\times6$ \citep{bana2010} \\
    Trees & Domes 2.5 wide; wider domes would cover the paths
          & Point symbols from 4.7 (Jehoel, reported in
            \citep{schmitt2026guidelines}) or 6 \citep{bana2010} \\
    Forest & Open-land dots with a tree dome every 6
           & An isolated symbol should not resemble the marks of a texture
             \citep{wabinski2022review} \\
    Position & Cone 6 wide, 2.4 above the buildings; nothing on the margin
             & Dome of 12, found by two thin lines on the margin
               \citep{lve2023} \\
    North & Compass rose, a filled star, asked for by readers
          & Arrows made of lines, never filled \citep{lve2023,bana2010} \\
    Map edge & Line where the map ends, asked for by readers
             & No frame \citep{bana2010,invisible2024,lve2023}; the sources
               disagree \citep{wabinski2022review} \\
    Braille & Dots cut flat at about 0.48; readers preferred lower dots
            & 0.64--0.94 on signs \citep{ada2010}; 0.5
              \citep{wabinski2022review} \\
    Letters & Capitals 10 high on the plate, 7 on the legend
            & 10 \citep{lve2023}; 16--51 on signs \citep{ada2010} \\
    Arcades & Ridges 0.6 wide every 1.2 along the edge
            & Readers asked for very fine dots, like sandpaper, at street level,
              which a 0.4 nozzle cannot print \\
    Forbidden & Ridges on a base 0.6 high, which is free for 1 along the edge
              & Readers asked for ridges that start at street level, inside a lower
                kerb, with some space between; a blank space between textures, of
                no given width \citep{bana2010} \\
    Ways & Between two walls, widened to 3, or to at least 2.1 where there is no
           room for two; a few stay closed
         & At least 3 between symbols \citep{bana2010} \\
    \bottomrule
  \end{tabularx}
\end{table}

\section{Iterations with blind readers}\label{sec:iterations}
The design moved in short loops. A source suggested a choice, blind readers
touched a printed plate, and the program changed, usually within a day.
Table~\ref{tab:iterations} lists the rounds. Most comments came from readers of
Corifea APS, an Italian social promotion association. They were collected in
conversation or in messages, without a written protocol, and the author summarises them here.

\begin{table}[!tbp]
  \centering\small
  \caption{Rounds of comments, 2026, summarised by the author. Versions refer to
  the program.}
  \label{tab:iterations}
  \begin{tabularx}{\textwidth}{@{}l >{\raggedright\arraybackslash}p{0.33\textwidth} Y >{\raggedright\arraybackslash}p{0.115\textwidth}@{}}
    \toprule
    When & Who, and what they touched & What came out & Version \\
    \midrule
    23 Oct & Team meeting; first city plates, made with Touch Mapper
           & Add landmarks and reference points
           & before the tool \\
    9 Nov  & City-centre map with only two levels and double thickness
           & Clearer difference; rule of thumb of 2--3 heights and 3--5 textures;
             whole buildings missing, so try orienteering maps
           & before the tool \\
    Nov    & Three blind readers of Corifea APS, with the first orienteering
             plates, surfaces made by the slicer, and samples of other patterns
           & Ironed surfaces liked; infill patterns hard to tell apart; patterns
             chosen for the first pilot
           & first experiments \\
    24 Nov & First pilot: blind readers, and sighted participants wearing
             blindfolds, with the city plates and their audio guide, the first
             orienteering plates and sculpture models
           & City plates easy to understand, but information missing; Braille without sharp
             tips and in the right code; QR code; labels oriented to north;
             arcades raised and textured; trees lower than buildings and rounded
           & first experiments \\
    2 Dec  & An acquaintance tried the maps
           & Liked, but constant guidance is needed
           & --- \\
    5 Dec  & Four blind readers of Corifea APS, and sighted participants wearing
             blindfolds, plates printed before 0.4.0; two blind readers had
             commented on the plates the evening before
           & Compass rose; meadow and forest, hedge and wall clearly different;
             blunted building edges, lower Braille, rounded cone; notches on the
             fountain ring; legend with only what is on the plate, in two columns,
             print above Braille; scale with ticks; map edge you can feel; letters
             without serifs, smaller and more spaced; raised QR corners and the
             word ``QR''; no border around meadow and forest; restricted areas
             starting at street level, with a lower kerb and some space inside it;
             test difficult cases
           & 0.4.0--0.6.0, 0.9.0 \\
    13 Dec & Public event: sighted and blind visitors, large plates of Bologna
             centre and of the Giardini Margherita park, audio guide
           & Directions need an introduction; print letters requested; textures
             recognised; restricted areas and vegetation sometimes confused;
             meadow a bit dense; frame and keys to change; smoothed samples liked
           & 0.7.0--0.8.0, not yet touched \\
    21, 23 Dec & Three blind readers of Corifea APS, with the program (version
             0.8.6)
           & Pages accessible; Build hard to find; cone to be placed before the
             build; an explanation beside each choice; size of the bed and of the
             plate confused; help for the keyboard
           & 0.9.0, not yet tried \\
    \bottomrule
  \end{tabularx}
\end{table}

\subsection{First plates and first pilot}\label{sec:firstplates}
The first plates were maps of Bologna that Marco Mastrogiovanni, president of
Corifea APS, who is blind, made with Touch Mapper and printed himself. In October
he asked for more landmarks and reference points. On 9 November he had the
city-centre map reprinted with only two levels, streets and buildings, and double
thickness, and found the difference clearer. From these trials came a rule of
thumb of two to three heights and three to five clearly different textures,
because at equal height a fingertip does not tell small shapes apart. We later
found similar limits in the guidelines
\citep{bana2010,invisible2024,wabinski2022review}.

\begin{figure}[!tbp]
  \centering
  \begin{subfigure}[b]{0.326\textwidth}
    \includegraphics[width=\linewidth,alt={White plate with raised buildings and textured lawns; arcades and
      walls are printed in blue.}]{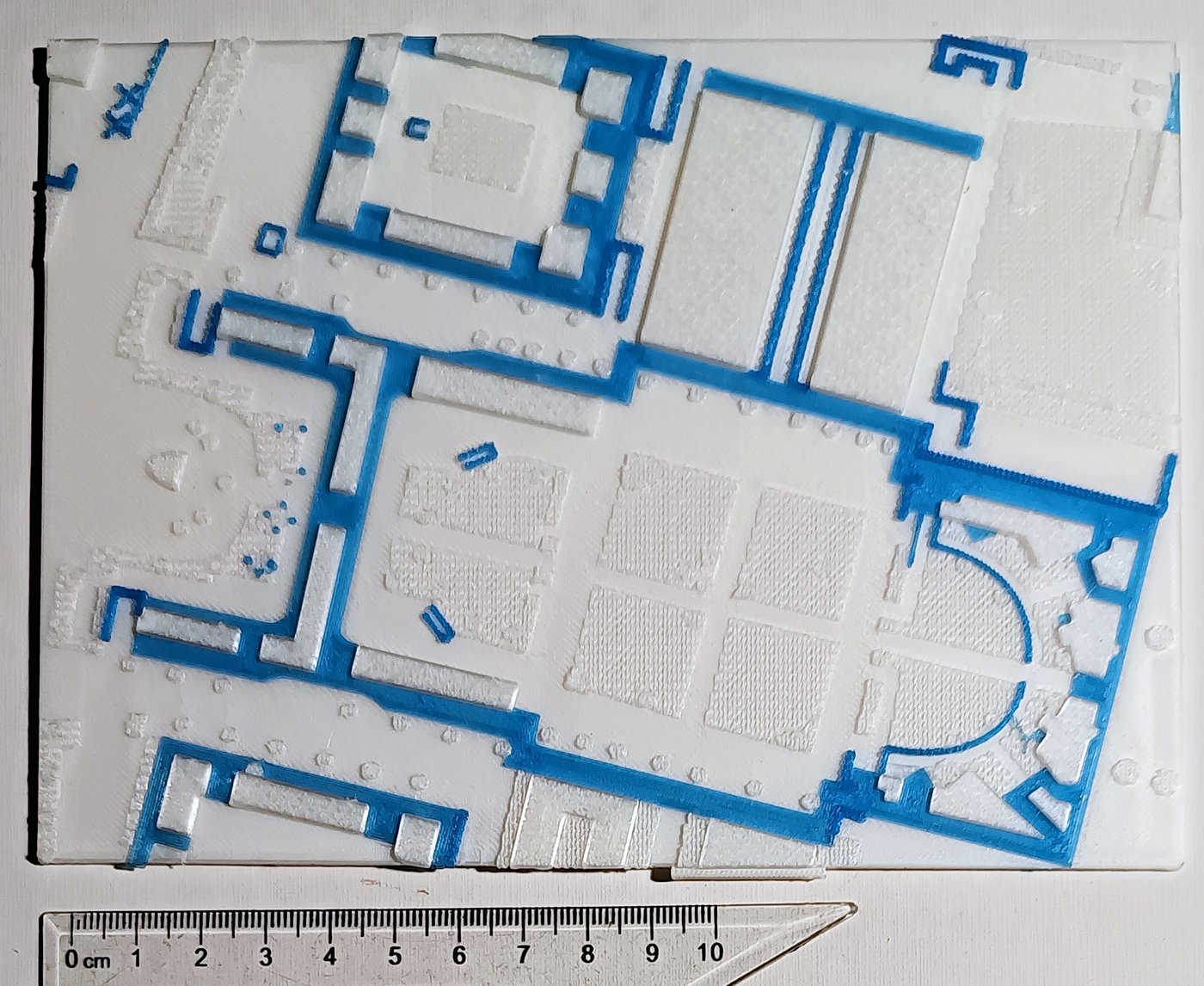}
    \caption{First experiment}
  \end{subfigure}\hfill
  \begin{subfigure}[b]{0.258\textwidth}
    \includegraphics[width=\linewidth,alt={All-white plate with buildings, lawns and trees in low relief.}]{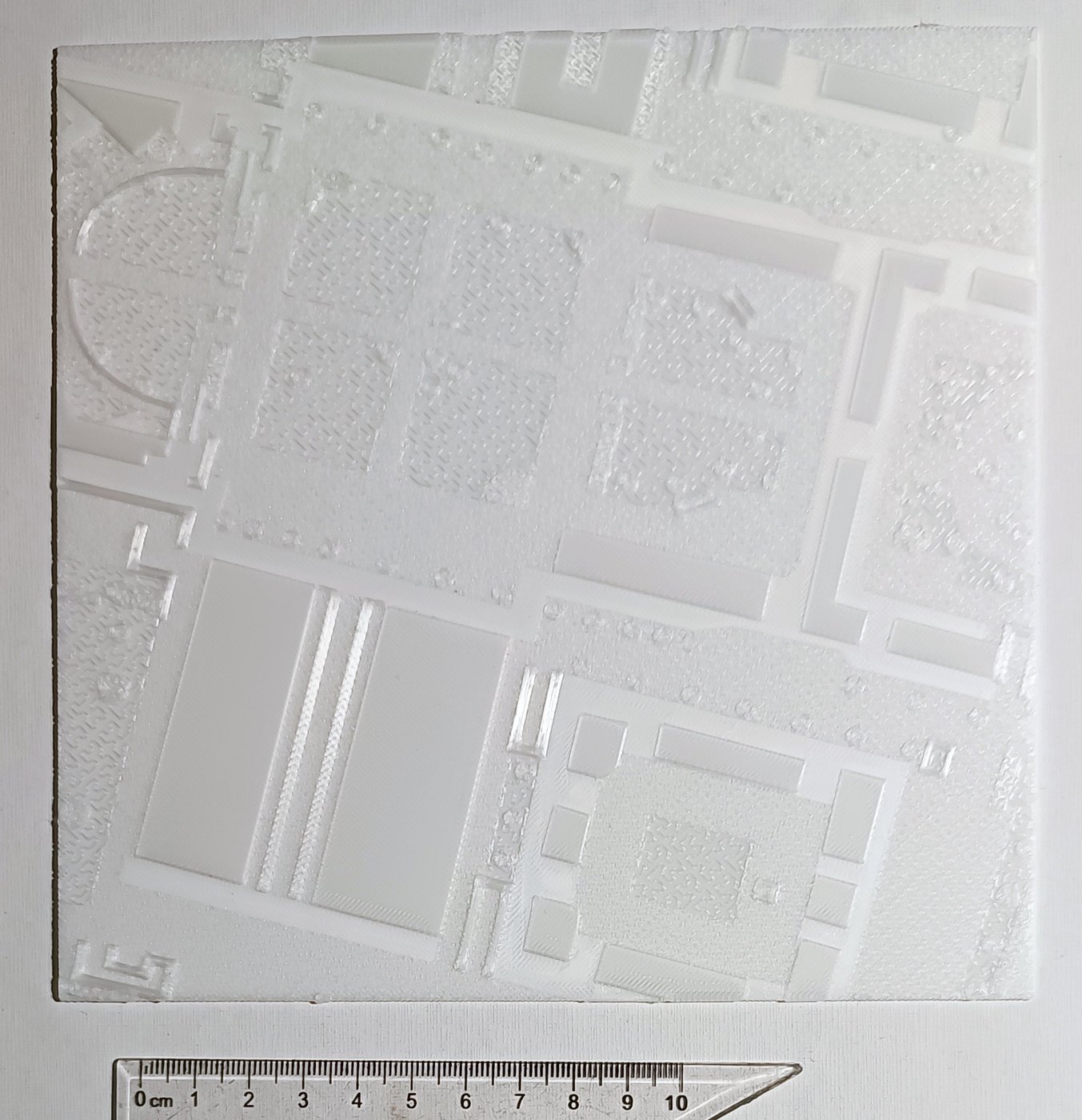}
    \caption{First experiment}
  \end{subfigure}\hfill
  \begin{subfigure}[b]{0.366\textwidth}
    \includegraphics[width=\linewidth,alt={White plate with a Braille title and a scale bar at the top; beside it
      a smaller plate lists seven symbols, each with its name in Braille.}]{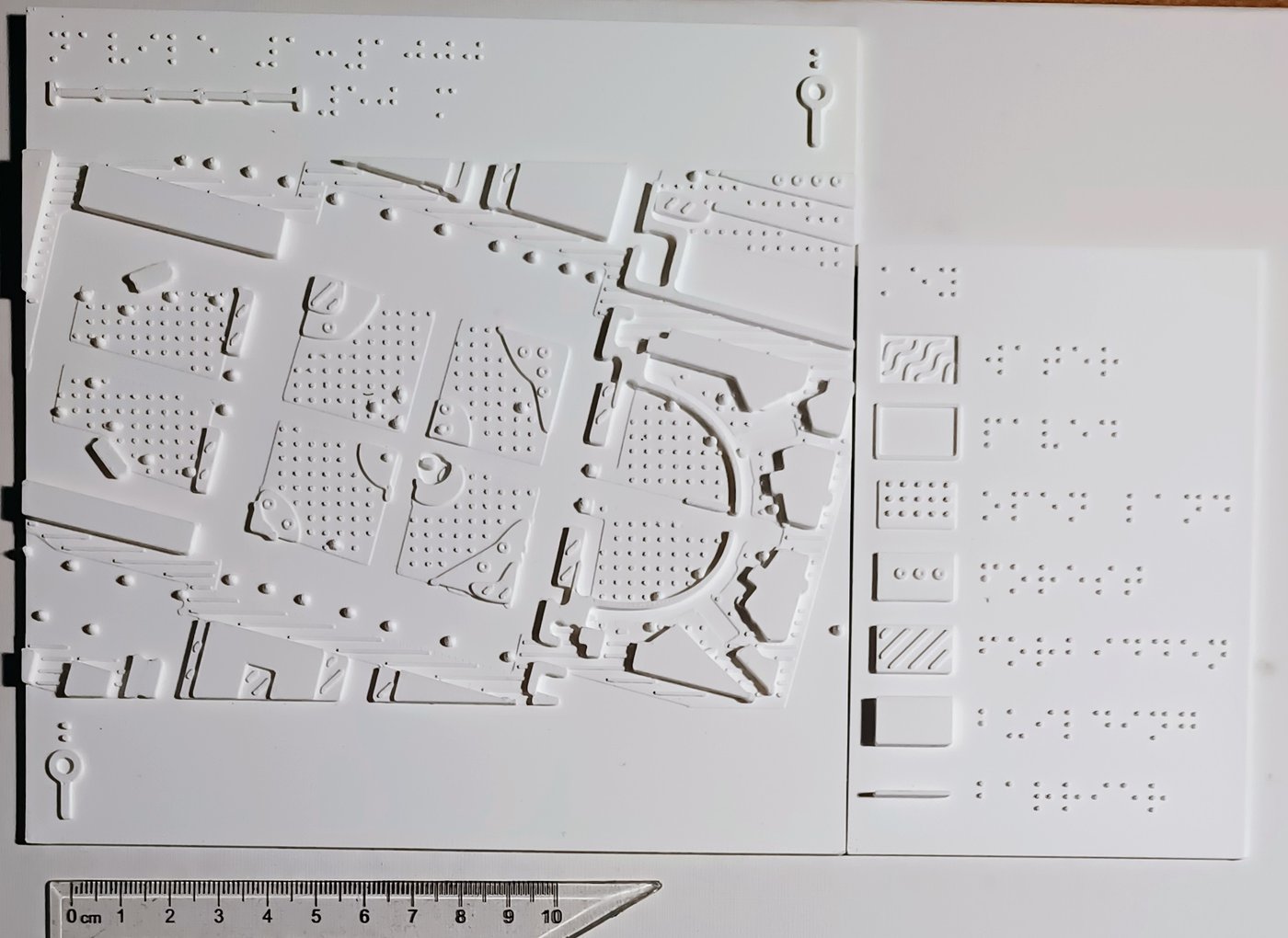}
    \caption{Legend in Braille}
  \end{subfigure}
  \par\medskip
  \begin{subfigure}[b]{0.4525\textwidth}
    \includegraphics[width=\linewidth,alt={White plate with the title NAVILE in Braille and raised letters, a
      cone and a black and white QR code; beside it a legend names nine
      symbols in Braille and in raised capital letters.}]{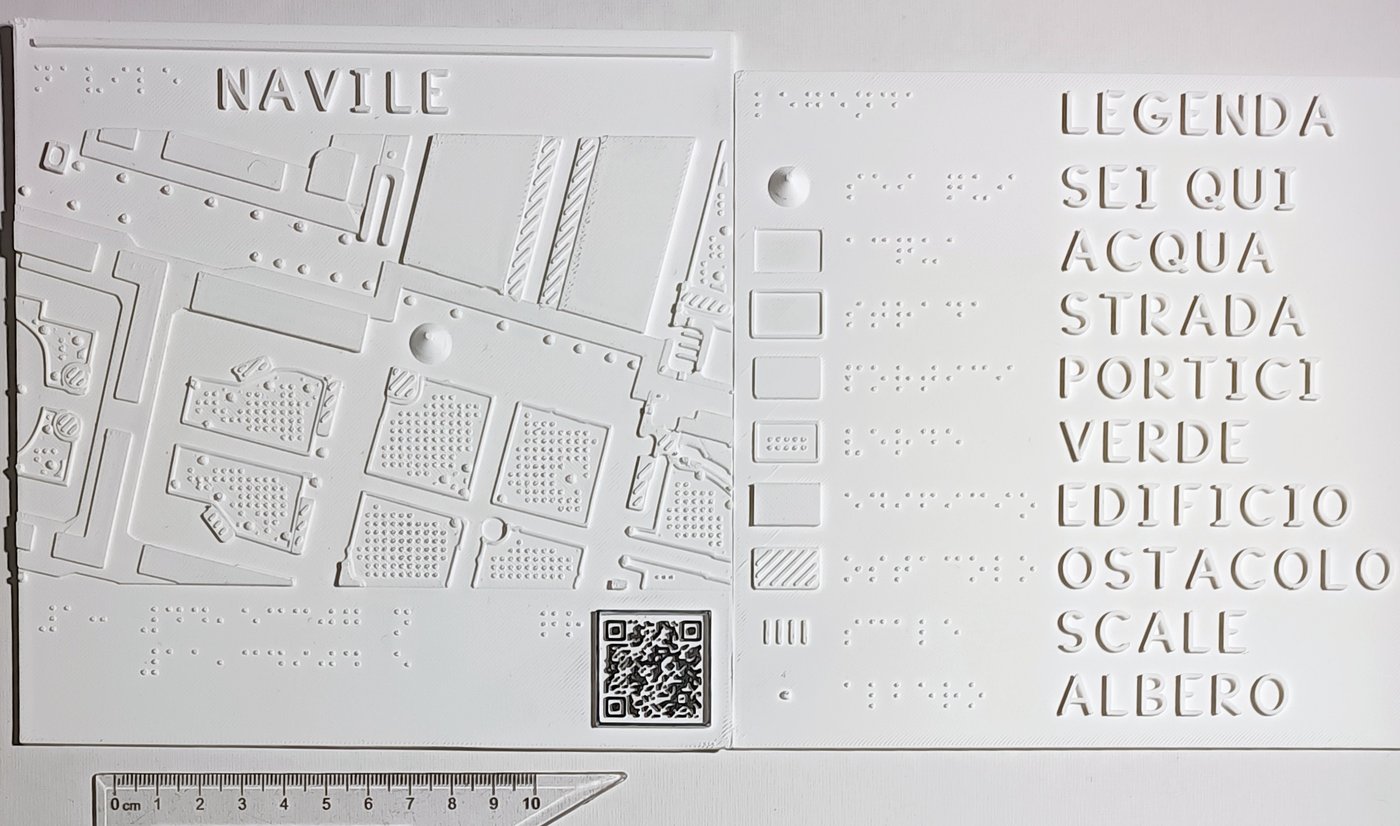}
    \caption{Print letters and QR code}
  \end{subfigure}\hfill
  \begin{subfigure}[b]{0.2517\textwidth}
    \includegraphics[width=\linewidth,alt={Small plate with a green tint: dotted lawns, smooth paths and wavy
      water, with a compass rose, a scale bar and Braille along the bottom.}]{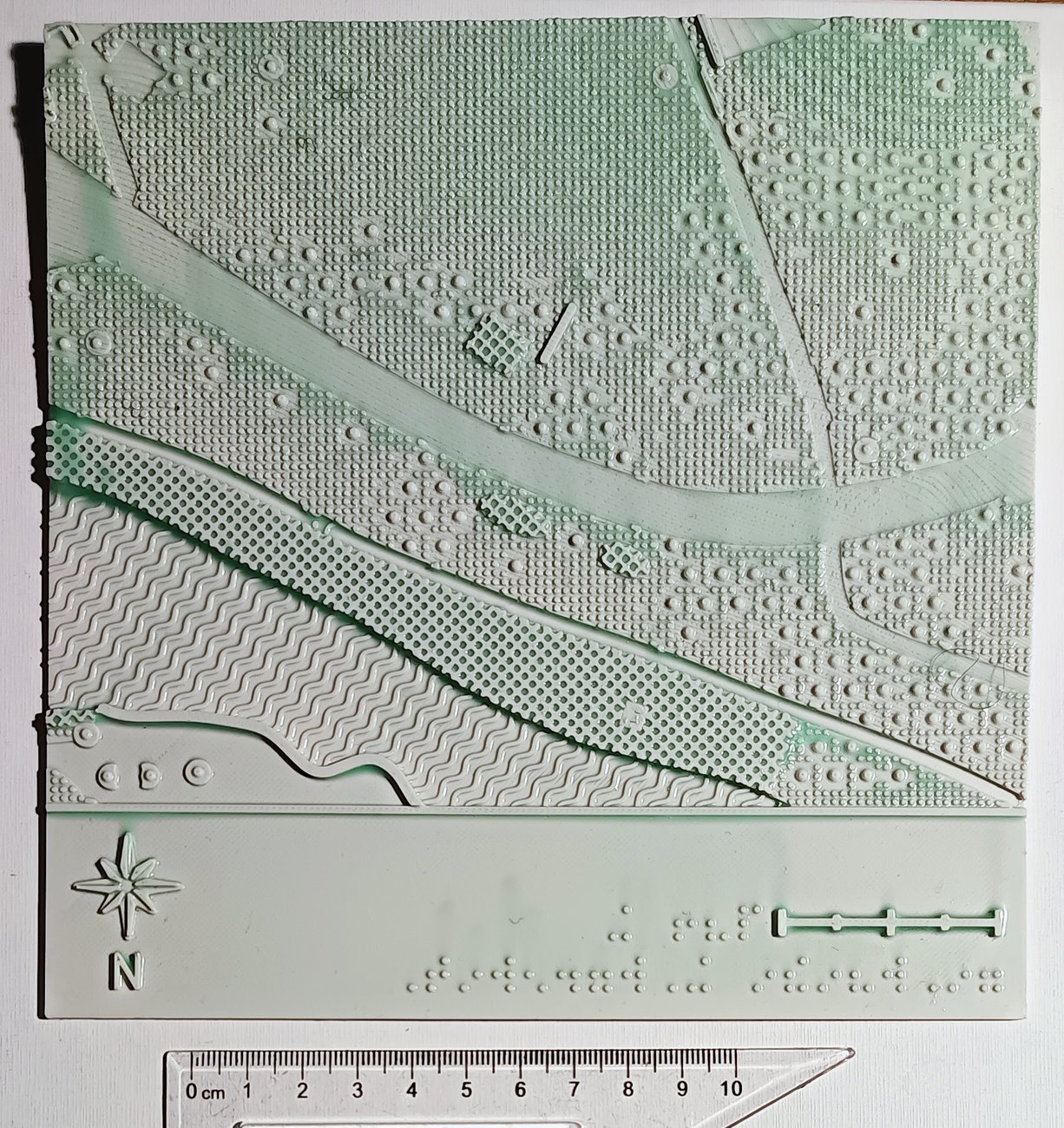}
    \caption{Resin}
  \end{subfigure}\hfill
  \begin{subfigure}[b]{0.261\textwidth}
    \includegraphics[width=\linewidth,alt={White plate with the title GIARDINI MARGHERITA in Braille and raised
      letters and a compass rose; below are dotted lawns with trees, smooth
      paths and wavy water. A thin line shows where the two tiles meet.}]{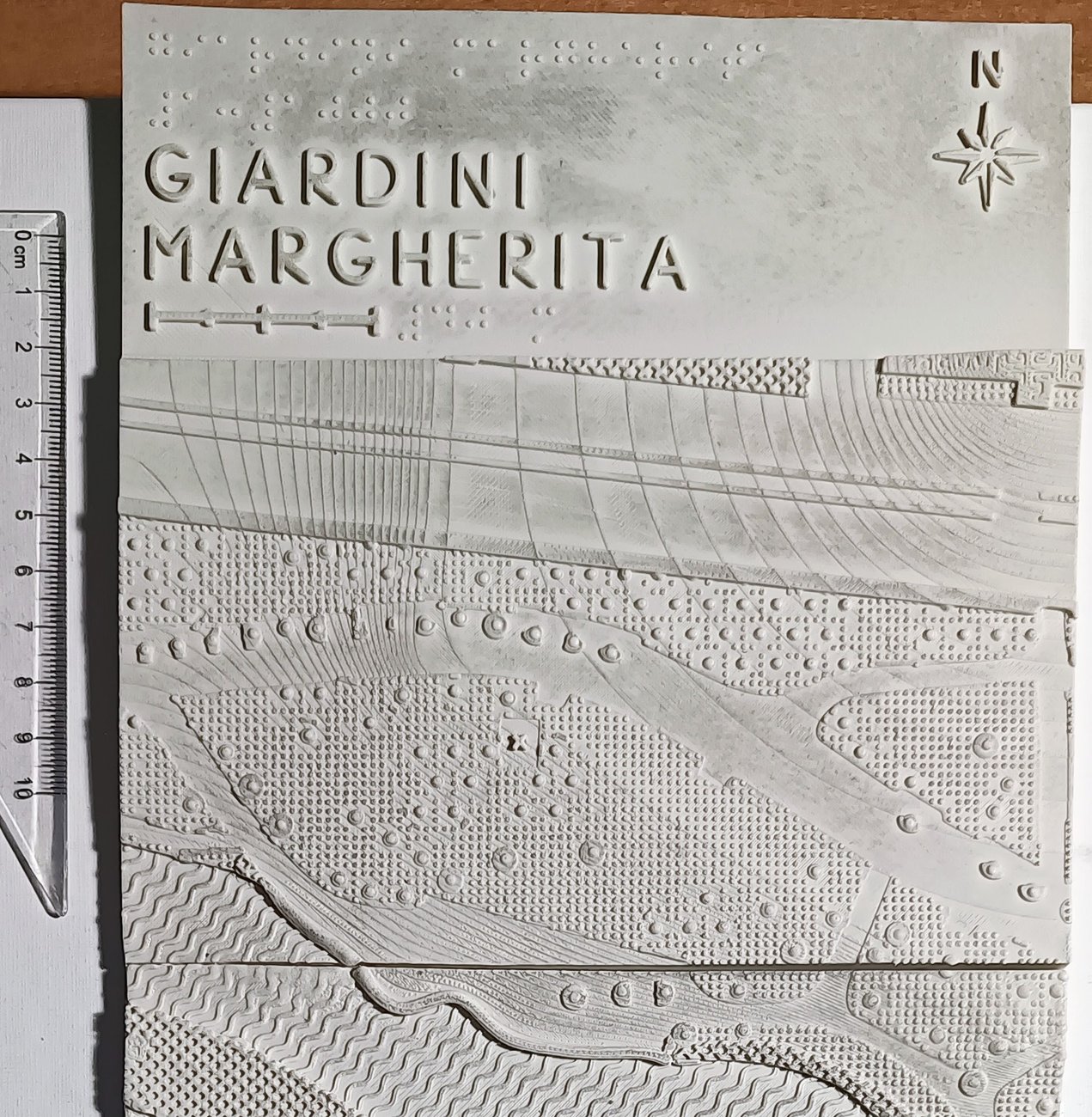}
    \caption{Chloroform}
  \end{subfigure}
  \caption{Printed plates, in the order they were made, next to a ruler in
  centimetres. (a), (b) First experiments: each layer of the map was a separate
  model without textures, and settings in the slicer (infill pattern, ironing)
  gave each one its surface. (c) A plate of the Navile area read by blind readers,
  with its legend in Braille on a separate plate (right). (d) A later plate with
  the title and the legend also in raised print letters, and a QR code. (e) A
  small sample of the Giardini Margherita park coated with resin. (f) A larger
  sample, in two tiles, smoothed with chloroform vapour. Photos: the author.}
  \label{fig:prints}
\end{figure}

Whole buildings were missing from these maps, so the team decided to try
orienteering maps. In the first experiments with the program each layer of the map
was a separate model, and the slicer gave each one its surface through its settings
for infill and ironing (Figure~\ref{fig:prints}a,b). In November three blind readers
of Corifea APS touched the first orienteering plates made in this way. They were
satisfied with the ironed surfaces, but found it hard to tell the infill patterns
apart. In the same session they touched samples of other patterns, and some of these
were chosen for the plate taken to the first pilot.

\begin{figure}[!tbp]
  \centering
  \begin{subfigure}[b]{0.50\textwidth}
    \includegraphics[width=\linewidth,alt={Three close-ups of several hands exploring a violet plate on a white
      table.}]{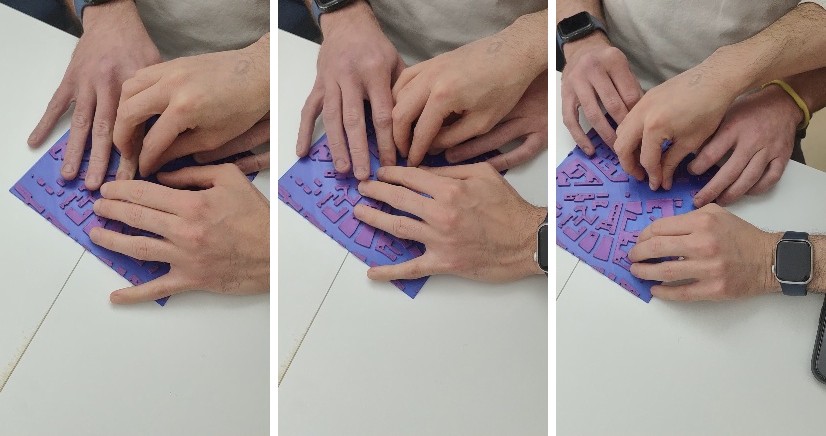}
    \caption{Violet plate}
  \end{subfigure}\hfill
  \begin{subfigure}[b]{0.47\textwidth}
    \includegraphics[width=\linewidth,alt={Hands of several people on a white table with four blue and violet
      plates; one person explores a blue plate with both hands. A violet
      model of a statue stands on the left.}]{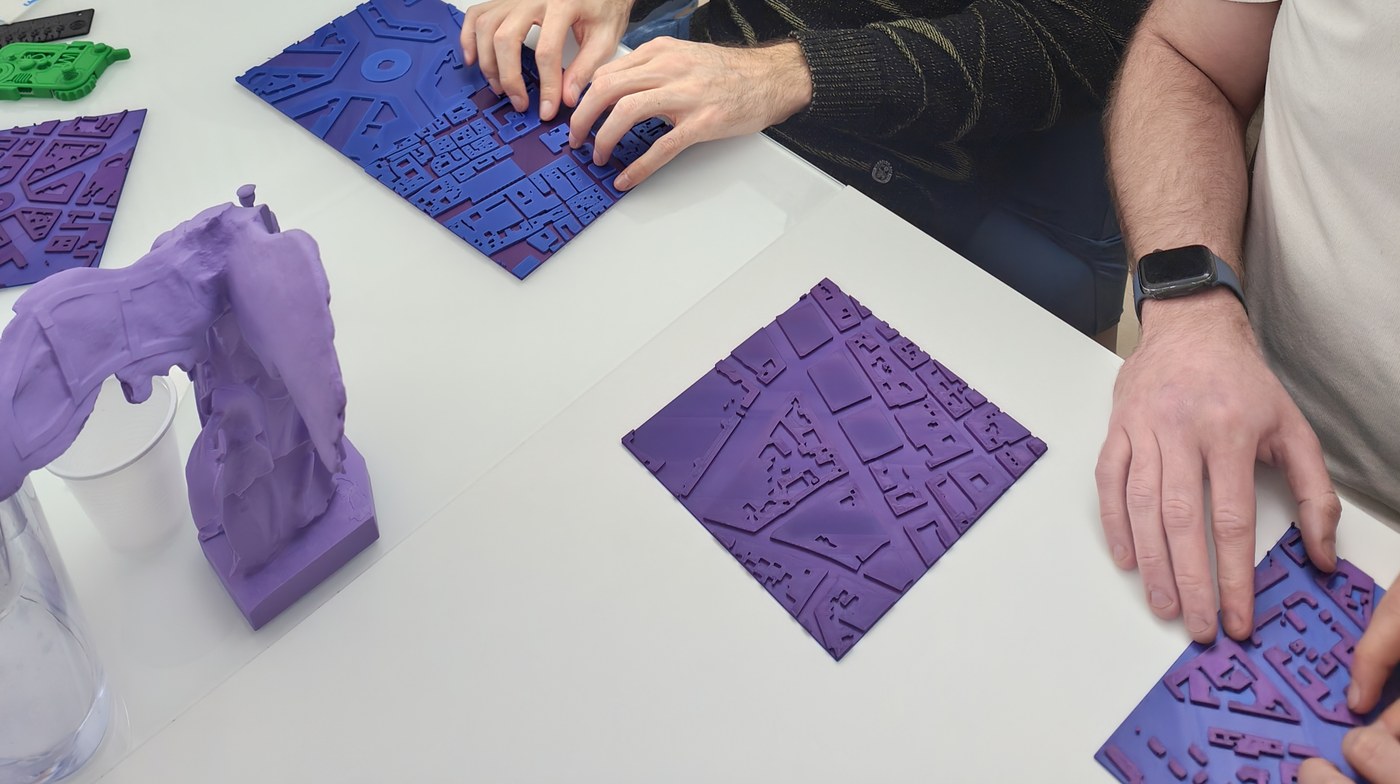}
    \caption{Blue plate}
  \end{subfigure}
  \caption{The first pilot, 24 November 2026, with plates of Bologna made with
  Touch Mapper and printed by Marco Mastrogiovanni. (a) Three frames of a video,
  at 1, 3 and 6 seconds: two readers explore a violet plate together, one resting
  the hands on the other's. (b) A reader explores a blue plate with both hands;
  other plates and a printed sculpture lie on the table. The pictures are cropped
  so that no face is visible. Photos: the author.}
  \label{fig:pilot}
\end{figure}

At the first pilot, on 24 November, blind readers, and sighted participants wearing
blindfolds, explored this plate, the first model of the Navile area and
Mastrogiovanni's plates, for which he had made an audio guide with ChatGPT
(Figure~\ref{fig:pilot}). The city plates were easy to understand, but buildings were
missing and some places were misread. The session also gave rules for Braille (no
sharp tips, the right Braille code for the language) and asked for a QR code to the
reference point, labels oriented to north, and trees lower than buildings and
rounded. Infill patterns and ironing were then abandoned. They were hard to make
distinct to the touch, and the operator had to set them in the slicer for each layer.
The program now builds the textures into the STL files, so these settings are no
longer needed.

On 2 December a person who tried the maps said that a reader needs constant guidance;
from this came the description text and the audio guide of
Section~\ref{sec:audioguide}.

\subsection{The December round}
On 5 December four blind readers of Corifea APS, and sighted participants wearing
blindfolds, touched orienteering plates printed before version 0.4.0, with higher and
lower reliefs and with fewer and more details (Figure~\ref{fig:prints}c,d). Their
comments were collected on that day and the next. The symbol for north was not understood,
and readers said that tactile maps usually carry a compass rose; the author then
proposed the rose of a bronze tactile model of the city, already tested with
blind people. Open land and forest felt the same, for the reason given in
Section~\ref{sec:design}, and so did hedges and walls; a hedge became a row of
small domes and a wall a smooth ridge. The corners of buildings felt too sharp,
and points on the Braille dots were the worst thing for a sliding finger, so
domes were cut flat, edges were rounded and the cone got a rounded tip. Readers
asked for a legend with only what is on the plate, a short scale with ticks, and
an end of the map that can be felt. They liked the QR code and the crossed ridges
of obstacles. 

Readers also asked for smaller and more widely
spaced letters, with corners rounded only slightly so that the N stays readable;
a legend in two columns with the print word above the Braille word next to each
symbol; and forbidden areas that start at street level, inside a lower kerb, with
some space between the ridges and the kerb. A
raised border around grass suggested an obstacle, while one can walk on grass,
and the border was removed. Readers found the scale of 1:1000 right, and asked to
test difficult cases, such as a forbidden area next to a building, on both sides
of a street or very narrow. They also asked for arcades with a rough surface like
sandpaper; with a 0.4\,mm nozzle such fine dots cannot be printed, and the arcades
kept their ridges. A separate written comment, from a person outside this group,
asked that natural obstacles feel different from man-made ones, which led to a class
for impassable vegetation, and suggested raising the streets, which has not been
tried. Versions 0.4.0 to 0.6.0 made most of the other changes. Two came only with
version 0.9.0, the print word above the Braille word and the free space in the
forbidden areas, where a base 0.6\,mm high takes the place of the kerb.

\subsection{A public event}
\begin{figure}[!tbp]
  \centering
  \begin{subfigure}[b]{0.285\textwidth}
    \includegraphics[width=\linewidth,alt={Two hands on a large plate with dark grey buildings and white streets;
      one index finger rests on a wide street.}]{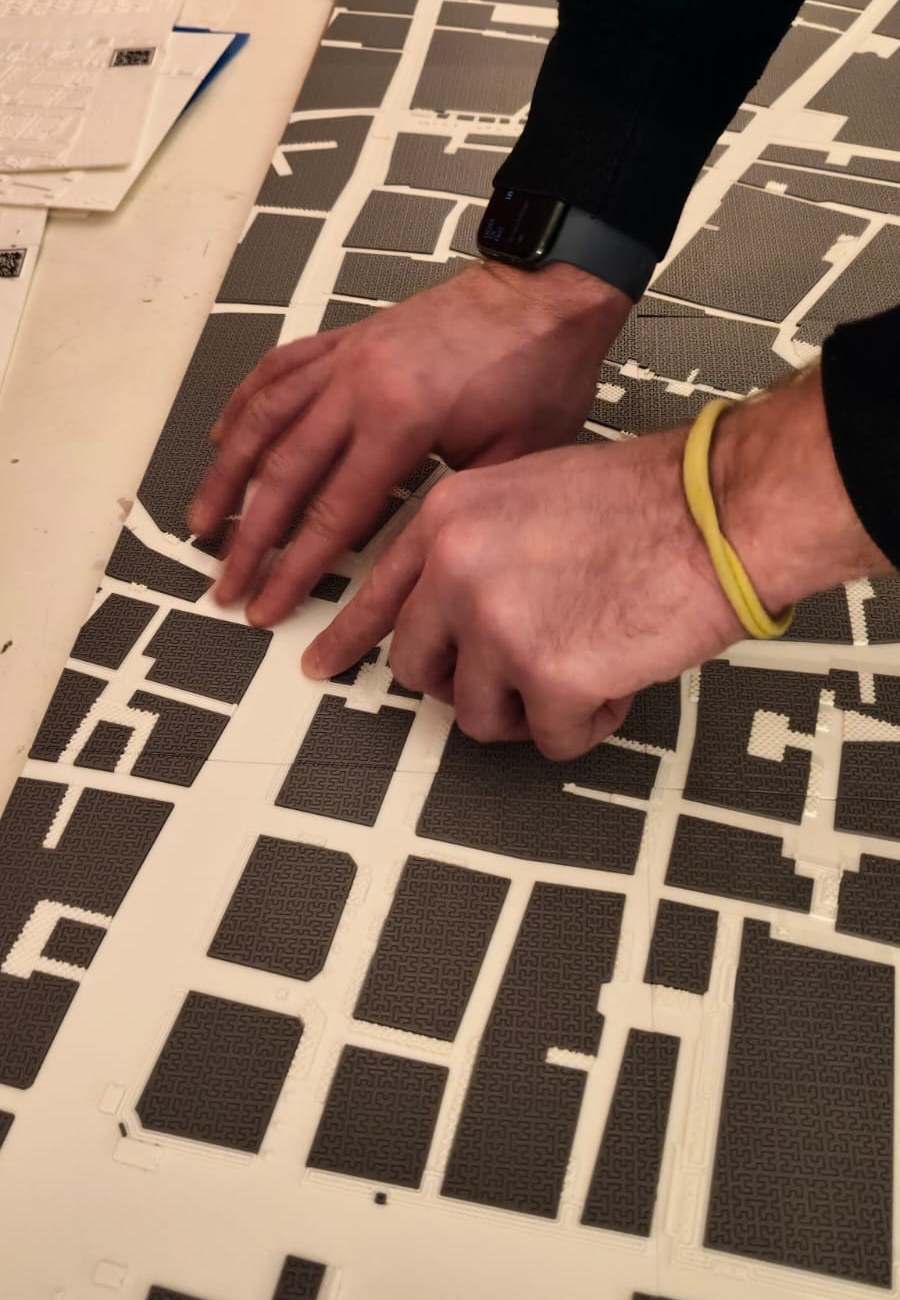}
    \caption{Centre of Bologna}
  \end{subfigure}\hfill
  \begin{subfigure}[b]{0.68\textwidth}
    \includegraphics[width=\linewidth,alt={Large plate of a park in green, blue and white: lawns with trees, a
      long lake, paths and buildings. Around it are a compass rose, a
      tactile legend, two QR codes and the paper map.}]{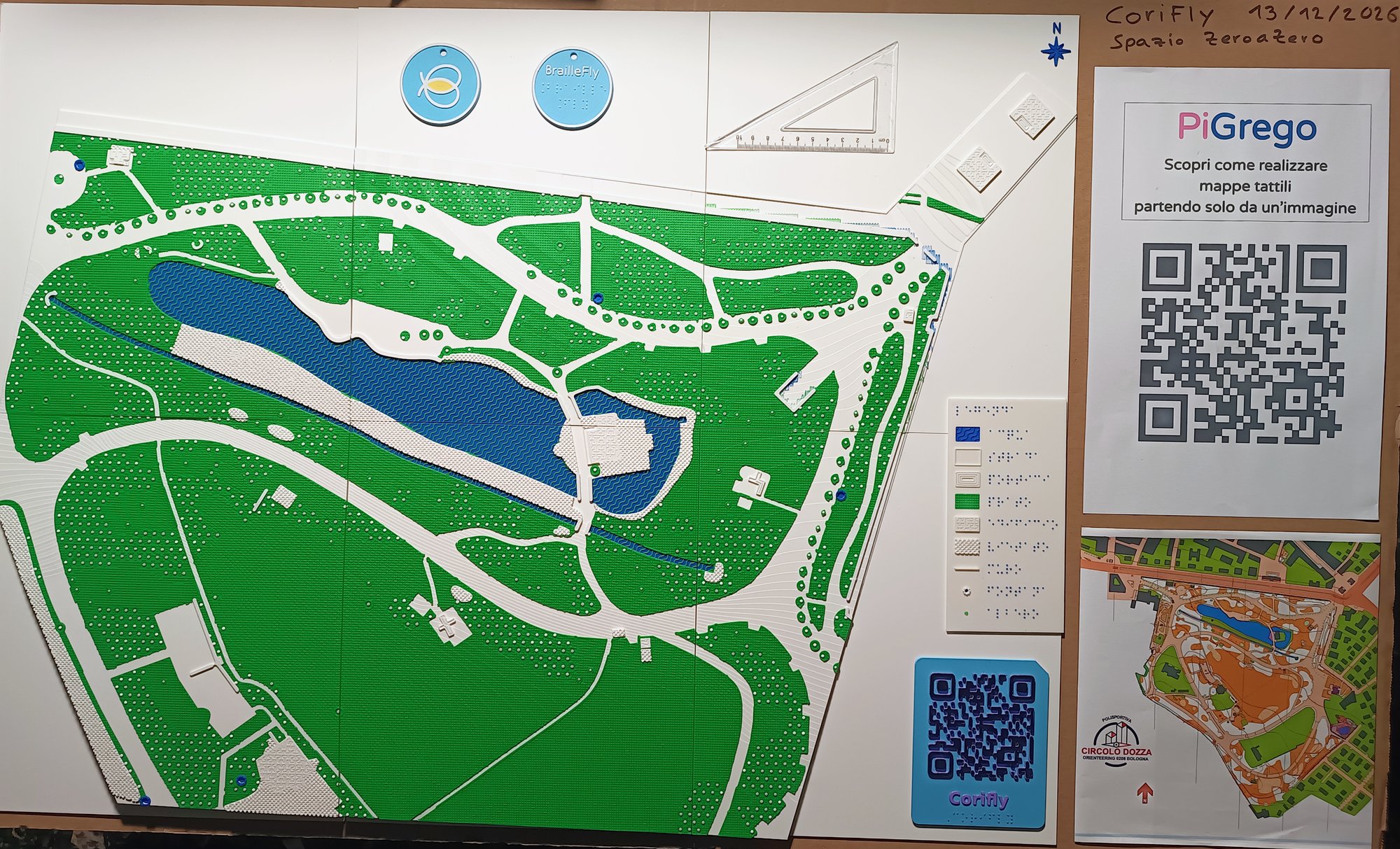}
    \caption{Giardini Margherita park}
  \end{subfigure}
  \caption{The plates of the public event of 13 December 2026. (a) A visitor's
  fingers follow a street on the plate of the centre of Bologna, where buildings
  carry the maze groove. (b) The plate of the Giardini Margherita park, printed
  in colour in several tiles, with its tactile legend (right) and the paper
  orienteering map it comes from (bottom right), photographed after the event.
  Map: Polisportiva Circolo Dozza, Orienteering. Photos: the author.}
  \label{fig:event}
\end{figure}

On 13 December 2026 Corifea APS and the start-up BrailleFly held a public event
in Bologna with tactile maps, sculptures, architectural models and a 3D printer
at work. Two large plates built with version 0.5.1, the centre of Bologna and the
Giardini Margherita park, were each shown with a legend, a QR code and headphones
for the audio guide (Figure~\ref{fig:event}). Blind visitors, and sighted visitors
wearing blindfolds, explored them.

The experience was liked, and most visitors, blind and sighted, could follow the
guide fairly well. The main difficulty was the way the guide gave directions
(towards you, right, left), which confused people when nobody explained it first.
Braille read well, and visitors asked for print letters as well. The textures were
recognised, and fountains and trees were easy to find, though the open land felt a
bit dense to some and restricted areas were sometimes confused with impassable
vegetation. The frame of the map was as high as the ridges of the arcades and
could be confused with them, and the keys joining the tiles were too wide and too
thin. Versions 0.7.0 and 0.8.0, released within two days, spaced the open land
more widely, made vegetation softer, raised the frame to twice the height of the
arcade ridges and replaced the keys with dovetail tabs. No reader has touched
these changes yet.

Visitors also touched two samples smoothed after printing
(Figure~\ref{fig:prints}e,f), one coated with resin and one exposed to chloroform
vapour for 30 minutes under a glass bell in a fume hood. The smooth surfaces were
liked, the chloroform one most of all.

\subsection{An audio guide for a hand}\label{sec:audioguide}
The audio guide takes a listener along a route through the centre of Bologna
while one hand explores the plate (Appendix~\ref{app:audio}). It was drafted with
Gemini and Claude, in nine versions, and is read by a synthetic voice. Each of its
rules for giving directions to a hand comes from an error found while writing or
testing:
\begin{enumerate}[nosep]
  \item directions relative to the body, such as towards you or away from you,
        and never up or down;
  \item no words of slope, such as rising or steep, on a flat plate;
  \item no visual verbs and no colours;
  \item one name for each thing, and only certain information;
  \item first what the hand feels, then its name;
  \item streets recognised by their shape and arcades, without counting;
  \item one hand still as an anchor while the other explores;
  \item a place to return to when lost;
  \item real pauses in the text, and invitations to explore.
\end{enumerate}
In one check, an AI simulation followed each instruction literally on images of
the printed plate. Of 17 steps, 8 were correct, 3 ambiguous, 3 wrong, 2 weak and
1 could not be checked. The author then followed the guide by touch, as a sighted
person, and corrected the description of some surfaces, which an image does not
show. The event showed that the guide still lacks an introduction to the way it
gives directions.

\subsection{Blind readers try the program}\label{sec:trial}
On 21 and 23 December 2026 three blind readers of Corifea APS tried the program
itself, version 0.8.6, and sent their comments in voice and written messages. One
downloaded it and started it with a screen reader, one went as far as building a
plate, and one looked mainly at how accessible the pages are. All three found the pages
accessible, and met difficulties with the order of the page and with its words. The
Build button was hard to find once the other options were open. One reader found the
setting of the cone only after a build, in the window for the textures, although the
first page had it too, among the other options. Some names were obscure and had no
explanation beside them. It was not clear which size was the bed of the printer and which the plate, and
the help for choosing the area of the map spoke only of the mouse.

In version 0.9.0 the Build button is the last control of the page and stays in view.
Above it is one line that gives the state of the build or, when a value cannot be
used, names the field and says what to type there. The cone is on the first page, a
button shows under each choice what it does, the bed is given by its two sides, and
the help also describes the keyboard. Nobody in this group has tried these pages yet.

One of the readers had also spoken with two other blind people, one of them a visitor
of the event, and reported that they did not seem convinced by tactile maps. In the
reader's view, some blind people want a support to understand a place and others prefer
the mental map they make for themselves.

\section{Discussion}\label{sec:discussion}
\paragraph{Starting from a map that already exists.}
Systems that start from geographic databases must decide what to show and how to
simplify it. An orienteering map has already made many of these decisions, because
a mapper surveyed the ground at walking scale and classified it with an
international symbol set \citep{isom2017,issprom2019}. The price is a dependence
on the map. The program reads only vector PDFs, it must know the colours of each
mapping program, and most club maps are private, so a plate can be shared only
with the club's permission, as it was for the maps in this paper. A map drawn from
OpenStreetMap can be made for any area, and its data carry an open licence, but it shows less
and can close ground where people walk (Figure~\ref{fig:osm}). Its colours must be known
too. Before version 0.10.0 had rules for them, a stream on one of these maps became a wall.

\paragraph{Guidelines, readers and settings.}
Most of the guidelines we used were written for tactile graphics on paper or for
signs \citep{bana2010,lve2023,nps2008}; only In-VisIBLe addresses 3D models
\citep{invisible2024}. Some departures in Table~\ref{tab:design} follow from
printing in layers, such as the domes cut flat. Others came from readers, who
asked for a compass rose and for a line at the map edge although the guidelines
advise against a frame. Our readers were few, and readers can disagree about the
same printed symbols, as in the study by Brittell et al.\ \citep{brittell2018}. We
therefore recorded each departure, so that a later study can test them one by one,
and made each value a setting, as Jiang et al.\ did for maps of street
intersections \citep{jiang2023}. The cost is size. Whether an operator who is not a
specialist finds the right one among 671 settings has not been tested.

\paragraph{Building the tool with an AI assistant.}
The short loops of Section~\ref{sec:iterations} depended on changing the program
within a day of each round. The author, who is not a software developer, did this
with an AI coding assistant, while organising the sessions with readers. This also
brings a risk. The code has hundreds of automatic tests but has not been reviewed
by another person.

Three defects of version 0.8.6 had gone unnoticed. When we checked ten whole maps line
by line, 925 walls and fences drawn in pure black were missing on six of them, 33\,km
on the ground. Ways between two walls were closed (Section~\ref{sec:ways}), and 130
dashes of paths had become small walls. Neither the automatic tests nor the comparison
with the PDF had shown any of this. The defects came to light when we built more places
and looked at each plate beside its map. Each of them changes where a reader can pass,
so we advise that a person compare a plate with its map by eye before a blind reader
relies on it and, when the map comes from OpenStreetMap, with the place itself.

\section{Limitations}\label{sec:limits}
The feedback is qualitative. It comes from a few readers, most of them from one
association, and from visitors of one event, with no measured usability study and
no ethics review. The author designed the plates, collected the comments and
summarised them, and is a member of the association, so the comments may be more
favourable than those of independent readers. The readers of December touched plates
printed before version 0.4.0, and the event used plates built with version 0.5.1.
The features added from version 0.7.0 on have not been touched by any reader. Among
them are the dovetail tabs, the soft bumps of impassable vegetation, low walls,
stairs, the ways between walls, the free edge of forbidden areas, the rows of vineyards
and the print word above the Braille on the legend. No reader has touched a plate that
this program made from OpenStreetMap. The plate, the description and the audio guide were used together, and none
of them was tested alone. We have no record of a blind person using a plate to walk
a real route.

Marco Mastrogiovanni, who is blind, had made and printed city plates with Touch Mapper
(Section~\ref{sec:firstplates}). Three blind readers have tried the program, but as
far as we know no blind person has made a plate alone with it, from the PDF to the
printed object, or used a version later than 0.8.6.
Comparing a plate with its map needs sight, so a blind operator cannot yet check a
plate alone. People have installed and used the program on Windows only; the automatic
tests also run on Linux, and Mac has not been tried. The sizes are tuned to one
printer with a 0.4\,mm nozzle, and no plate has been printed with another nozzle.
The Braille dots, about 0.48\,mm high, are below the minimum for signs in the ADA
standards \citep{ada2010}; readers preferred them lower, but they have not compared
heights side by side.

Some places on a map are still shown wrongly or left out. The rule for ways looks only
at walls, so a gap in a hedge, or between a hedge and a wall, can be narrow or closed on
the plate. On three of the ten maps we checked, 39 dashes of short paths still become
small walls. Thick grey lines and green lines 0.4\,mm wide, found on some maps, are left
out; they probably stand for walls that can be crossed and for strips of impassable
vegetation. If the chosen area includes the margin of the sheet, the white paper
becomes forest, because white is the colour of forest on these maps, and a wall hidden
under a white box, such as the printed legend, still appears. On the maps of
OpenOrienteeringMap a power line has the colour and the width of a wall and becomes a wall
on the plate, while railways and marshes are left out. The description
text lists forest in its legend, while the legend plate
reads forest through the ``tree'' entry. The colours of any source other than OCAD,
OpenOrienteering Mapper and OpenOrienteeringMap must be taught to the program once. The code has had no
security audit.

\section{Conclusion and future work}\label{sec:conclusion}
pdf-map-to-stl turns an existing orienteering map, or a map drawn from OpenStreetMap, into
a tactile plate without redrawing it. Each plate of the default size that we built at
1:1000 took less than four minutes. The defaults
come from published guidelines and from blind readers, and
Table~\ref{tab:design} records where they depart from the sources.

The next step is a measured study with blind readers on real routes, as Eraslan et
al.\ did on a university campus \citep{eraslan2026}, including the
features added after the event. Plates from other printers and nozzles, and maps
from other clubs, would show how far the settings carry. More places built both from a club's
map and from OpenStreetMap would show how much the second leaves out. A blind operator should
also make a plate alone with a screen reader, from the PDF to the printed object.

\section*{Declarations}
\paragraph{Software and data availability.}
The source code of version 0.10.0 is public on GitHub under the GNU Affero
General Public License, version 3 or later, and archived on Zenodo
\citep{pdfmaptostl}, with three
sample maps of Bologna from NightB-O, a blog of night orienteering training in
Bologna \citep{nightbo}. Version 0.9.0 is archived as
\href{https://doi.org/10.5281/zenodo.25697318}{doi:10.5281/zenodo.25697318}, and version
0.8.6, which the first version of this paper described, as
\href{https://doi.org/10.5281/zenodo.25623400}{doi:10.5281/zenodo.25623400}. The six maps
of Section~\ref{sec:oom} were made on the website of OpenOrienteeringMap on 28 December
2026. The
3D-printable models of the two plates of the public
event are on Zenodo under the CC BY-NC 4.0 licence, together with the audio guide
and the main files that version 0.8.6 builds for the area in
Figure~\ref{fig:navile} \citep{zenodo_bologna}.

\paragraph{Conflict of interest.}
The author is the copyright holder of the program and a member of the
start-up BrailleFly, which printed plates for the project, and of the association
Corifea APS, which gathered the comments of blind readers; the two organised the
event of 13 December 2026. Bambu Lab, maker of the reference printer, donated A1
mini and H2C printers to the project team; the H2C printed the two large plates of
the event.

\paragraph{Use of generative AI.}
The code of the program was written with Claude Code (Anthropic) under the
author's direction. The audio guide was drafted with Gemini (Google) and Claude and
is read by a synthetic voice (Google Chirp 3 HD). The first draft of this paper and
the changes of its second version were written with Claude; the author then revised
the whole text and takes full responsibility for its content.

\paragraph{Ethics and consent.}
No formal study was run and no ethics review was sought; readers gave their
comments in conversation or in messages during the design work. The paper names one reader, Marco
Mastrogiovanni, who agreed to it, gives only the initials of two others, and quotes
no reader word for word. The visitor
whose hands appear in Figure~\ref{fig:event}a agreed to the publication of the
photo.

\paragraph{Acknowledgements.}
We thank Marco Mastrogiovanni, G.\ and L., the three blind readers of Corifea APS who
tried the program, and the other readers of the association, for their time and
their comments; NightB-O for the sample maps; Polisportiva Circolo Dozza,
Orienteering, for the maps of Bologna; the contributors of OpenStreetMap, and Oliver
O'Brien and David Dixon for OpenOrienteeringMap; Bambu Lab for the printers; and Spazio
ZeroaZero for hosting the event.

\bibliographystyle{unsrtnat}
\bibliography{references}

\appendix
\newcommand{\apause}[1]{\textit{[pause #1\,s]}}
\newcommand{\ui}[1]{\textsf{#1}} %

\section{The audio guide of the Bologna plate}\label{app:audio}
This is the English long version of the audio guide used at the public event, as
read by the synthetic voice: 980 words, 7 minutes 13 seconds, with 25 pauses
written into the text. ``Porticoes'' are the arcades of the paper. An Italian
version and a short version of about 3 minutes in each language also exist; the
four audio files and their texts are on Zenodo \citep{zenodo_bologna}.

\begin{quote}\small
In front of you is the tactile map of central Bologna, from Via Broccaindosso
to Piazza Maggiore. In the corner nearest to you, on the left, there is a box.
The Braille text reads: Bologna, scale one to one thousand. In the part of the
box nearest to you is the scale bar: it is forty metres long, divided into four
sections of ten metres. On the right side of the box is the North star: North
is the edge farthest from you. \apause{3}

Now run both palms over the map, slowly. Streets and squares are low and
smooth. Porticoes are parallel lines, slightly raised. Buildings and restricted
areas are the highest features, twice as high as the porticoes. Buildings have
a surface slightly rougher than the streets. Restricted areas, such as closed
courtyards and gardens, have a cross-hatched texture. \apause{3}

Find the cone, on the right-hand part of the map. That is Spazio Zero a Zero,
in Via Broccaindosso: we are here. \apause{3}

From the cone, follow Via Broccaindosso towards you, until you reach a wide
street with lines of porticoes on both sides. This is Strada Maggiore: it will
guide you to the Two Towers. \apause{3}

Follow Strada Maggiore to the left, with your fingers between the two rows of
porticoes. Other streets branch off to the sides: stay on the wide street. As
you move along, you feel the rows of porticoes break off: each break is a
street branching off. \apause{3}

After a long stretch, on the side away from you, a long, narrow square opens
up, running straight towards the far edge. This is Piazza Aldrovandi.
\apause{2}

Along the middle runs a long line of dots: these are the trees. Halfway along
the line there are two circles: these are larger trees. There are also a few
small crosses. Along the right side there is a row of small tall blocks: these
are the market kiosks. Behind them run the lines of the porticoes. \apause{3}

Now go back to Strada Maggiore, right opposite Piazza Aldrovandi. A little to
the right, on the side towards you, there is a smooth, almost square space,
closed on every side by lines of porticoes. This is the portico of the Basilica
of Santa Maria dei Servi. \apause{3}

Continue along Strada Maggiore to the left. You reach a large crossroads where
many streets meet, like the spokes of a wheel. \apause{2}

Here you feel two small raised squares, close together and separate from the
other buildings. These are the Two Towers, the Garisenda and the Asinelli
tower. If you get lost, always come back here. \apause{3}

Before moving on, run one finger around the crossroads and follow each street
that starts here for a short way. \apause{3}

Now a check with both hands. Keep one finger of your left hand still on the Two
Towers. With your right hand, take the street that starts next to Strada
Maggiore, on its side towards you. It runs diagonally, towards you and to the
right. Follow it for quite a way, until a wide, smooth triangle opens up, with a
few cross-hatched areas. This is Piazza Santo Stefano. The square widens as you
move away from the Two Towers: its narrow tip is on the side of the towers.
\apause{3}

Bring your right hand back to the Two Towers. \apause{2}

From the Two Towers, take the wide street that goes to the left, almost
parallel to the edge nearest to you. This is Via Rizzoli, much shorter than
Strada Maggiore. \apause{3}

Follow Via Rizzoli with your left hand. With your right hand, explore the area
next to the street, on the side towards you. You feel small blocks of buildings
and narrow lanes, packed like a grid. This is the Quadrilatero, the old market
quarter. \apause{2}

Follow one of the lanes with a finger, to where it comes out. \apause{3}

Continue along Via Rizzoli to the end. The street ends, and a large smooth
space opens under your fingers. \apause{2}

Move a little further to the left and towards you. You are in Piazza del
Nettuno. Look for a small raised circle, the fountain symbol in the legend. This
is the Fountain of Neptune. \apause{3}

A little further to the left you touch a large building that reaches the left
edge of the map. This is Palazzo d'Accursio, the City Hall. The map shows only
part of it. \apause{2}

Go back to the fountain and move a little to the right. Here there is a large,
isolated building, surrounded by smooth space. The part towards the far edge is
Palazzo Re Enzo, with a small cross-hatched courtyard on its left side. The
part towards you is Palazzo del Podestà. \apause{3}

In the middle of the building, between the two palaces, you feel a porticoed
passage shaped like a cross. This is the Voltone del Podestà, which connects
Via Rizzoli to the square. \apause{3}

Go past the building towards you and lay your whole palm on the smooth space.
This is Piazza Maggiore, the largest square on the map. \apause{3}

Run your palm around the edges of the square. On the far side is Palazzo del
Podestà. Along the right side runs a long line of porticoes: this is the
Portico dei Banchi. Towards you is San Petronio. \apause{3}

Keep one hand in the middle of the square. With the other, move further towards
you: you find the largest and most compact block in this area. This is the
Basilica of San Petronio. Follow it with your palm: it stretches a long way
towards you. \apause{3}

Follow the right side of San Petronio, towards you. Next to it runs a street
with the lines of a long portico on its right side. This is the Pavaglione
portico: behind it is the Archiginnasio, the old seat of the university.
\apause{3}

Now you know the main places on the map. Explore freely. If you get lost, go
back to the Two Towers or to Piazza Maggiore, and start again from there.
\end{quote}

\begin{figure}[!t]
  \centering
  \begin{subfigure}[b]{0.72\textwidth}
    \includegraphics[width=\linewidth,alt={Web page with the orienteering map on the left and, on the right, a
      column of fields above a bar with the Build button.}]{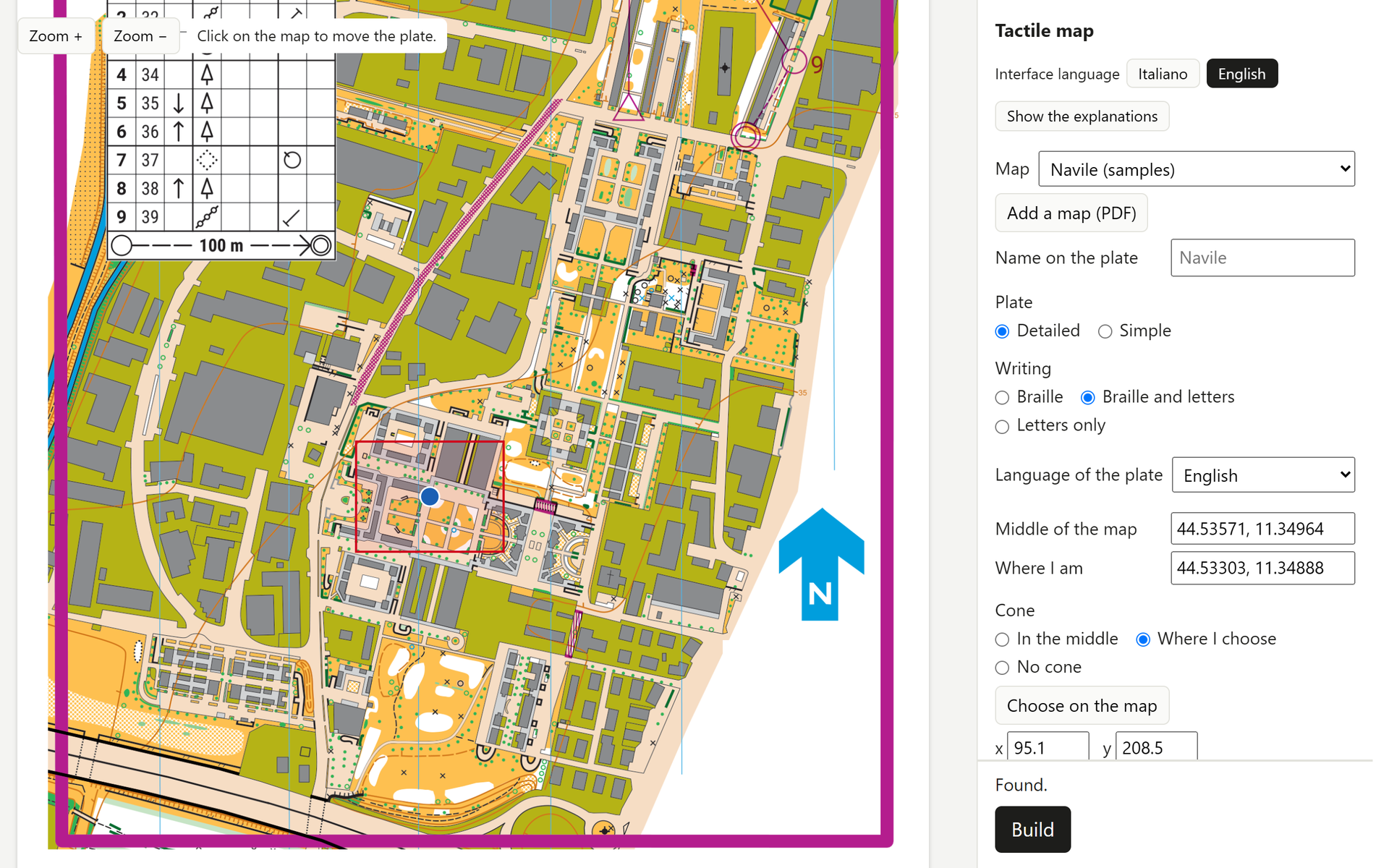}
    \caption{The first page}
  \end{subfigure}
  \par\medskip
  \begin{subfigure}[b]{0.72\textwidth}
    \includegraphics[width=\linewidth,alt={The same page with a preview of the plate in place of the map; the bar
      now has the buttons Build, Save the files and Adjust.}]{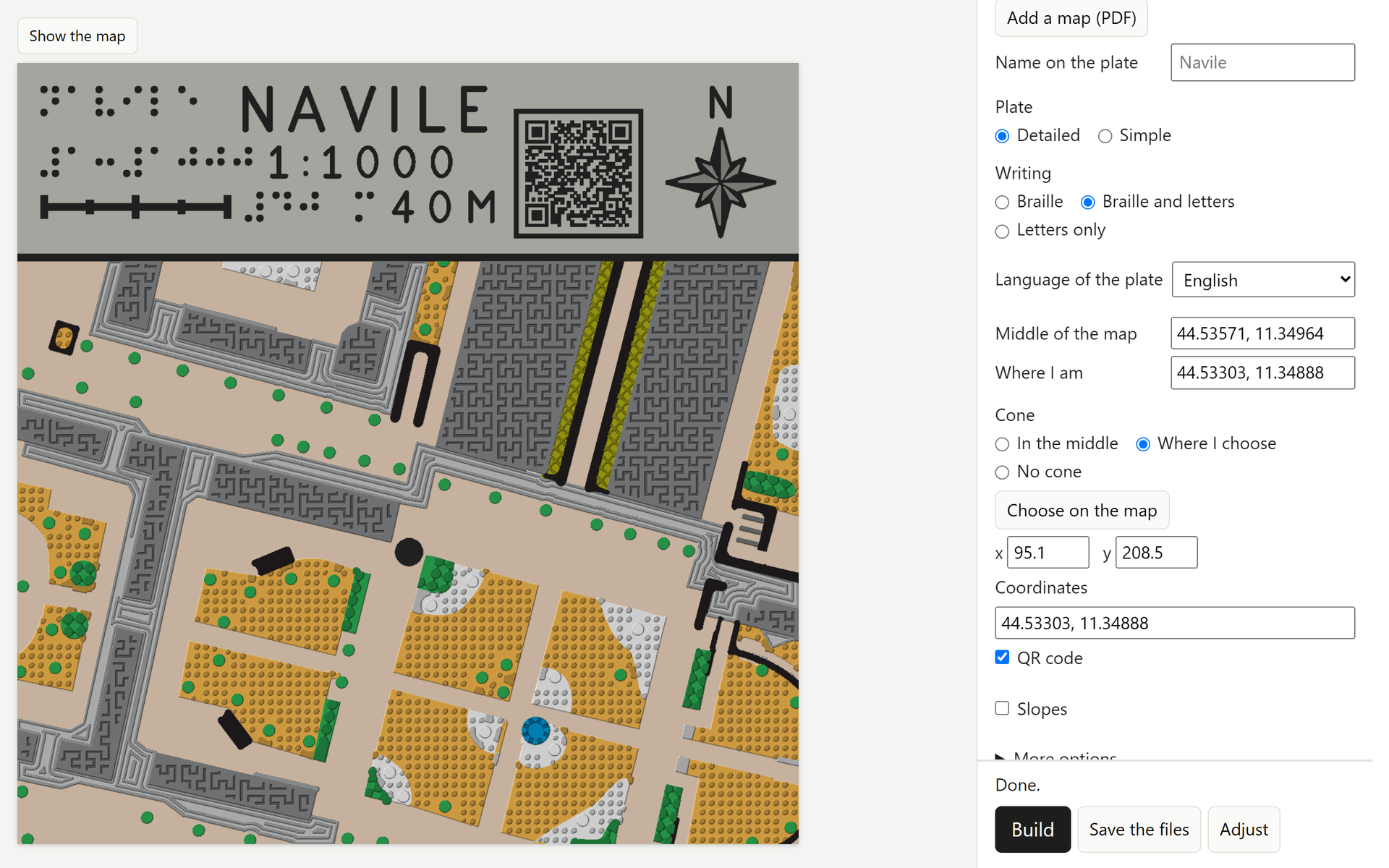}
    \caption{After \ui{Build}}
  \end{subfigure}
  \caption{Making a plate. (a) On the right are the steps of
  Section~\ref{sec:making}. \ui{Where I am} is the place where the reader will
  stand, and the page answers \ui{Found}. On the map, the red rectangle is the part that goes on the plate, centred on the blue dot.
  \ui{More options}, further down, holds the shape, the size and the scale of the
  plate, the bed of the printer and \ui{All settings}. The bar with \ui{Build} stays in
  view. (b) The preview of the plate has replaced the map.
  \ui{Save the files} saves the plate as one model and as one file per layer, with
  the legend and the description text. \ui{Adjust} opens the window of
  Figure~\ref{fig:ui-settings}a.}
  \label{fig:ui-make}
\end{figure}

\begin{figure}[!t]
  \centering
  \begin{subfigure}[b]{0.72\textwidth}
    \includegraphics[width=\linewidth,alt={Window with a tilted 3D view of the plate on the left and, on the
      right, a list of twelve layers, each with a height in millimetres and
      a texture.}]{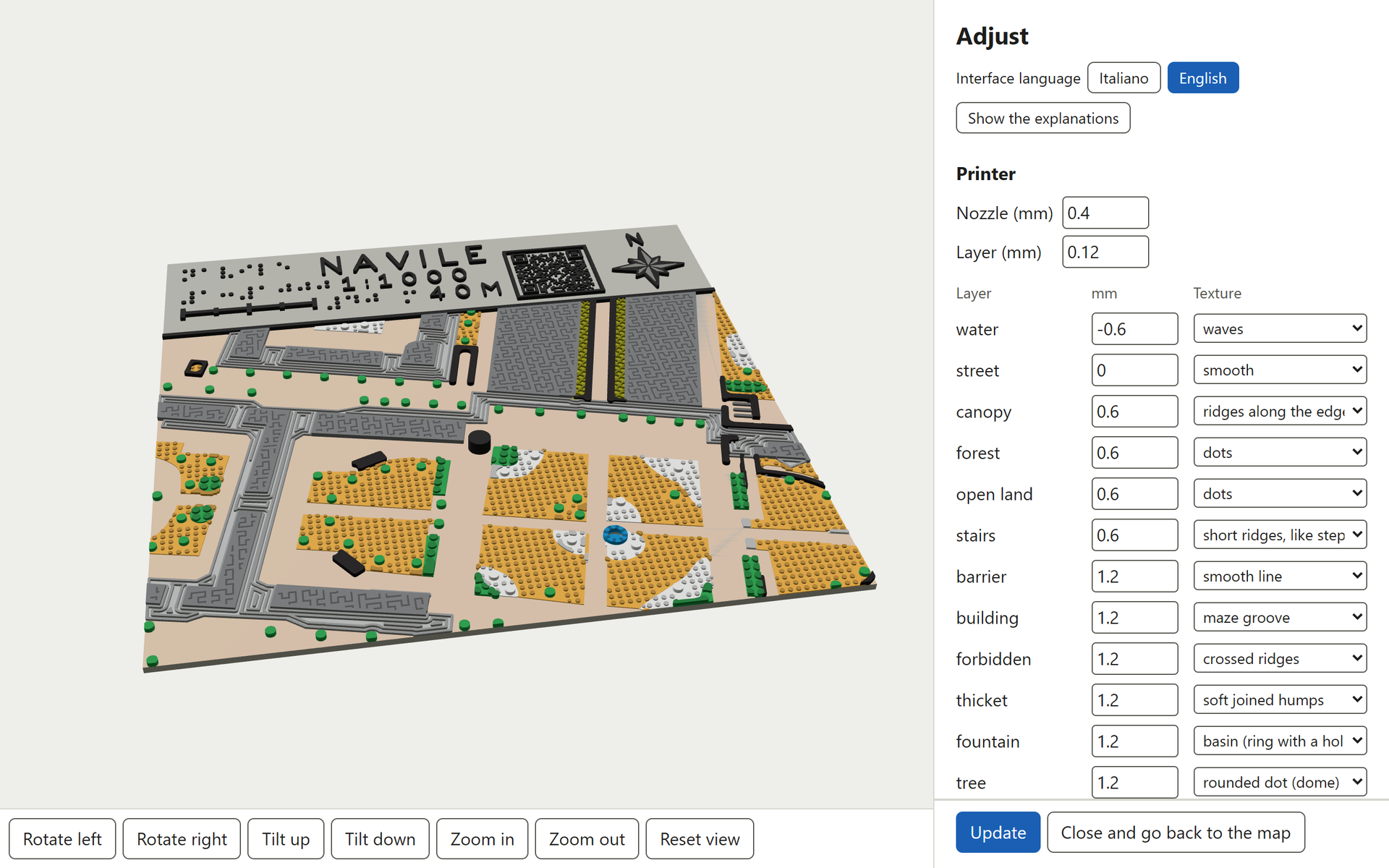}
    \caption{\ui{Adjust}}
  \end{subfigure}
  \par\medskip
  \begin{subfigure}[b]{0.53\textwidth}
    \includegraphics[width=\linewidth,alt={Page titled All settings, with the buttons Basic and Advanced, a
      search box and groups of settings. The Printer group is open and a
      help box explains Layer height.}]{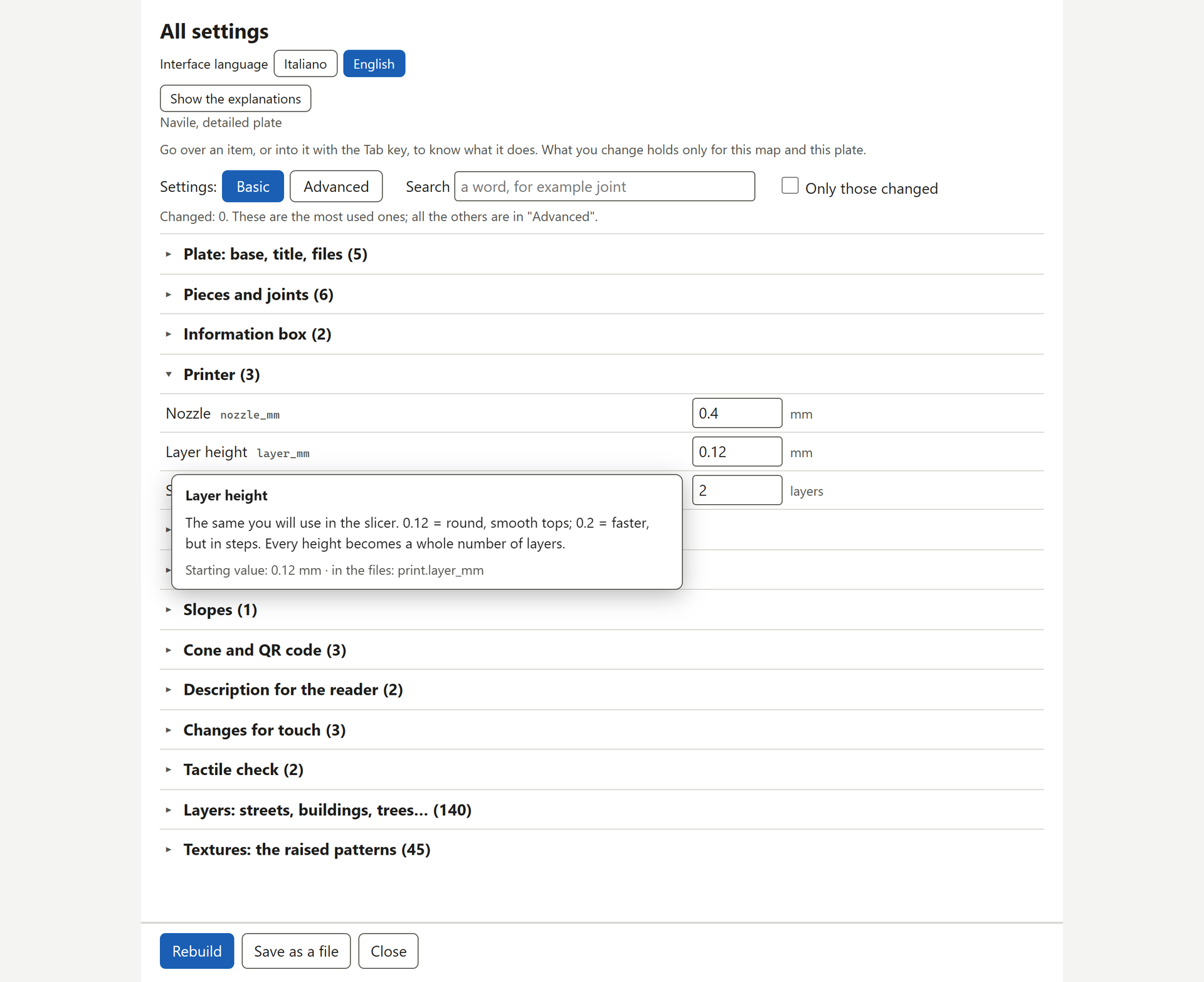}
    \caption{\ui{All settings}}
  \end{subfigure}
  \caption{Changing the settings. (a) On the left is a 3D preview of the plate; on
  the right are the height in millimetres and the texture of each layer. A new
  height shows in the preview at once; \ui{Update}, in the bar at the bottom, builds the
  plate again. (b) \ui{Basic} lists the 221 basic settings in groups, here with
  \ui{Printer} open, and \ui{Advanced} lists all 671. The box, here
  for \ui{Layer height}, shows the help text, the starting value and the name in
  the settings file.}
  \label{fig:ui-settings}
\end{figure}

\section{The interface}\label{app:interface}
Figures~\ref{fig:ui-make} and~\ref{fig:ui-settings} show the pages of version
0.10.0 in English, with the Navile sample map. \ui{Interface language} switches all
the pages between Italian and English; the language of the plate is a separate
choice, under \ui{Writing}.

\section{The description text of the Navile plate}\label{app:description}
These are extracts from the English text that version 0.10.0 writes for the plate in
Figure~\ref{fig:navile}b, for use with a screen reader. The full text is on Zenodo
\citep{zenodo_bologna}, among the files of version 0.8.6, which wrote the same text.

\begin{quote}\small\raggedright
\textsc{How to hold it.}
North is up, and every text reads left to right with north at the top. A
raised line shows where the map ends. At the top right is a compass rose, a
star: one half of each point is solid and the other is hollow. The top point,
with an N in letters on it, points north. [\dots]

\textsc{Legend (also on a separate plate).}
\begin{itemize}[nosep,leftmargin=1.2em]
  \item street, about 41\,\% of the map: flat, at plate level, smooth (framed on
        the legend).
  \item building, about 19\,\% of the map: raised 1.2\,mm, with a groove
        winding like a maze, a turn every 1.6\,mm. [\dots]
\end{itemize}

\textsc{Overview.}
Where each item of the legend is, with the map split into thirds across and
down:
\begin{itemize}[nosep,leftmargin=1.2em]
  \item open land: mostly at the bottom right, at the bottom centre and in the
        centre.
  \item building: mostly along the top. [\dots]
\end{itemize}

\textsc{Where it is.}
The mark is a tall cone, 85\,mm from the left and 63.5\,mm from the bottom of
the plate. It shows this place: 44.53303, 11.34888. [\dots] A QR code left of the
north symbol, in a raised frame, opens this place in a map app on a phone. [\dots]
\end{quote}

\section{The classes of map symbols}\label{app:classes}
Table~\ref{tab:classes} lists the 16 classes that the default settings show on a
plate, with the map symbols that each one gathers. Numbers and names follow
ISSprOM 2019-2 \citep{issprom2019}. Three more classes are recognised and off by
default: footpaths (505), contours (101) and the tags of cliffs (201, 202). The other
eight are not shown: outlines, dotted lines, small black dots, vegetation boundaries,
the course, north lines, grey lines and whatever matches no rule.

The rules depend on the colours in the PDF, which each source writes in its own way. Of
the 101 rules, 29 apply only to PDFs made with OpenOrienteering Mapper and 34 only to
those of OpenOrienteeringMap; the other 38 were made on maps exported by OCAD. On the maps of
OpenOrienteeringMap, roads, tracks and paths (502--505) are street, and undergrowth (407)
is forest. The settings file marks 30 rules with a question mark, because what the colour
stands for is still to be checked on more maps.

\begin{table}[!htbp]
  \centering\footnotesize
  \caption{The classes shown with the default settings. Heights in millimetres above
  the streets, texture included.}
  \label{tab:classes}
  \begin{tabularx}{\textwidth}{@{}l Y r >{\raggedright\arraybackslash}p{0.29\textwidth}@{}}
    \toprule
    Class & Map symbols & Height & Surface or shape \\
    \midrule
    Street    & Paved area (501) & 0 & Smooth \\
    Open land & Open land, with or without scattered trees (401--404);
                cultivated land (412); orchard (413)
              & 0.6 & Small domes every 2 \\
    Forest    & Forest (405); vegetation, slow running (406) and walk (408)
              & 0.6 & Open-land dots, a tree dome every 6 \\
    Vineyard  & Vineyard (414), only on the maps of OpenOrienteeringMap
              & 0.6 & Straight soft ridges 1.2 wide every 3 \\
    Canopy    & Canopy (522) & 0.6 & Ridges along the edge \\
    Water     & Water in blue (301, 302 and others) & $-0.6$ & Waves, up to $-0.24$ \\
    Building  & Building (521) & 1.2 & Maze-like groove \\
    Forbidden & Area that shall not be entered (520); out-of-bounds area (709)
              & 1.2 & Thin crossed ridges, 1 free along the edge \\
    Thicket   & Vegetation: fight (410); in PDFs from Mapper, also areas of
                uncrossable vegetation (411)
              & 1.2 & Soft bumps joined by saddles \\
    Hedge     & Uncrossable vegetation (411) & 1.2 & Row of small domes that touch \\
    Barrier   & Uncrossable wall (515) and fence (518); passable wall (513.1);
                line of a cliff (201, 202)
              & 1.2 & Smooth ridge at least 1 wide \\
    Stairs    & Stairway (532), found from its steps
              & 0.6 & One ridge for each step \\
    Tree      & Prominent large tree (417); prominent bush or small tree (418)
              & 1.2 & Dome 2.5 wide \\
    Fountain  & Small closed ring in the blue of water
              & 1.2 & Notched ring 5 wide around a hollow \\
    Object    & Prominent man-made feature, ring (530) and x (531)
              & 1.2 & Cross 3.5 wide \\
    Boulder   & Boulder (204); no rule finds it yet & 1.2 & Pentagon 4 wide \\
    \bottomrule
  \end{tabularx}
\end{table}

\end{document}